\documentclass[11pt,a4paper]{article}
\usepackage[numbers,sort&compress]{natbib}
\usepackage[margin=2.5cm]{geometry}
\usepackage[utf8]{inputenc}
\usepackage[T1]{fontenc}
\usepackage{amsmath,amssymb}
\usepackage{booktabs}
\usepackage{array}
\newcolumntype{L}[1]{>{\raggedright\arraybackslash}p{#1}}
\usepackage{multirow}
\usepackage{graphicx}
\usepackage{xcolor}
\usepackage{tikz}
\usetikzlibrary{positioning,arrows.meta,decorations.pathreplacing}
\usepackage[hidelinks]{hyperref}

\newcommand{\pending}[1]{\textcolor{red}{\fbox{\scriptsize ?}}\ignorespaces}%
\newcommand{\todo}[1]{\textcolor{red}{[\textsc{todo}: #1]}}
\makeatletter
\newcommand{\ci}[2]{{\ifx\@captype\@undefined\else\scriptsize\fi\,[#1,\,#2]}}
\makeatother
\providecommand{\appendixreset}{}
\providecommand{\appref}[1]{Appendix~\ref{#1}}   %
\newcommand{\M}{\,M}
\ifdefined\ifanon\else\newif\ifanon\fi
\newcommand{\anon}[2]{\ifanon#2\else#1\fi}   %

\title{Small Enough for One Core:\\Multilingual Streaming TTS with 4.6M Parameters}
\author{Andrija Petrovi\'c$^{1}$ \quad Boris Deliba\v{s}i\'c$^{1}$ \quad Milo\v{s} Mili\'cevi\'c$^{1,3}$ \quad Vasilije Todorovi\'c$^{2,3}$\\[4pt]
{\normalsize $^{1}$University of Belgrade, Faculty of Organizational Sciences}\\
{\normalsize $^{2}$University of Belgrade, Faculty of Mathematics \quad $^{3}$Factory Group, Belgrade}\\[2pt]
{\footnotesize\texttt{andrija.petrovic@fon.bg.ac.rs, boris.delibasic@fon.bg.ac.rs}}\\
{\footnotesize\texttt{milos.milicevic@factorygroup.com, vasilije.todorovic@factorygroup.com}}}
\date{}

\begin{document}
\maketitle

\begin{abstract}
Text-to-speech systems that cover many languages and clone voices have hundreds of millions of parameters; systems
of a few million parameters run on a processor but serve one language and a fixed set of voices per model. We measure how much of the
large systems' feature list one very small model can hold. The model has 4.6 million parameters---a phoneme encoder,
duration and prosody predictors, an acoustic stack and a differentiable source--filter vocoder---and is trained
on 123 hours of freely licensed recordings; one run of 3.4 hours on one graphics card reproduces the word error
and speaker similarity reported here.
The model speaks eight languages with a mean word error rate of 2.4\,\% on 100 test sentences per
language (95\,\% interval 1.9--2.8). On the same sentences its error is lower than that of Piper by 0.9 points on
average (0.4--1.4, seven shared languages) and of MMS-TTS by 6.7 points (5.7--7.7, six languages; 4.4 without Arabic, whose test text has no vowel marks), and does not
differ from that of Kokoro in English; these systems are three to eighteen times larger, and the first two
have one model per language.
On one processor core it synthesises 16--69 times faster than real time and, with text arriving word
by word, produces the first audio after 13--32\,ms of computation (80\,ms in Arabic); streamed output matches
whole-utterance output to a residual 59\,dB below the signal, and a model trained without the streaming restriction
has the same word error and speaker similarity and a predicted naturalness 0.19 higher on a five-point scale.
A voice recorded in one language reads the other seven: over all 88 voices this costs 0.4 points of word error
on average (0.2--0.6), independently of the amount of speech of the voice.
A cloning variant with 5.0 million parameters speaks in an unseen voice from a 7--13 second sample with lower word
error than XTTS-v2 (467\M) and OmniVoice (813\M) on average, at 12--53 times real time on one core, but with clearly
lower speaker similarity (0.38 in English and 0.24 in other languages, against 0.57--0.59 and 0.47--0.55).
A training stage that speaks the cloned voice in the languages its speaker never recorded and pulls that speech to
the speaker, with two frozen speaker networks as judges, raises the similarity in those languages to 0.40, the same
as in English, and the margin over other speakers from 0.13 to 0.21, for 1.2 points of word error; with one network as the judge the gain was 0.015.
Fine-tuning the model on one minute of a new speaker's speech takes four minutes on a graphics card and raises
similarity in English by a further 0.10; in the other languages the pulled model, from one sample, remains the more
similar.
Low voices sounded robotic until an over-smoothed spectral envelope from the acoustic
stack was reduced with a loss on the temporal spread of cepstral coefficients, a defect that word error did
not register and speaker similarity barely did.
Code, recipes and the model are released.
\end{abstract}

\section{Introduction}
\label{sec:intro}

Text-to-speech (TTS) is increasingly the last stage of a pipeline that ends in a language model: the text is
written word by word, a listener is waiting, and the speech has to start before the sentence is finished. Such a
pipeline often runs not in a data centre with a free graphics card but on a phone, in a browser, on a small
device, or on a server on which every processor core has to carry several conversations. In these settings the
size of the model is a functional property: it decides whether the model fits on the device, whether one core is
enough, and how many streams one machine can serve.

The systems that set the standard for capability are large. Multilingual models that clone a voice from a few
seconds of speech, such as XTTS-v2 \citep{xtts} and OmniVoice \citep{omnivoice}, have 467 and 813 million
parameters by our count and are run on a graphics card. At the other end, models of one to twenty million
parameters run on a processor \citep{piper,kittentts,nixtts,lightspeech}, so that a parameter count of a few
million is not new in itself. Systems of this size, however, are narrow: a model serves one language and a fixed set
of voices, and it needs the whole sentence as input. A user who needs several languages, a choice of
voices, a new voice and a short delay at the same time has to turn to the large systems, and for a language such
as Serbian none of the small systems we compare with has a voice at all.

This paper addresses the engineering problem that follows from this gap: a single speech model for products that
cannot rely on a graphics card. The model should speak several languages from one file of under twenty megabytes, let the
user choose a voice or add a new one from seconds or minutes of speech, accept its text word by word from a
language model, and produce audio that starts before the sentence is complete and does not differ from the audio
of the complete sentence. It should also be trained on freely licensed recordings only, so that the result can be
reproduced. We target eight languages (Serbian, English, French, Mandarin, German, Spanish, Russian and
Arabic) in one model of about five million parameters.

One family of designs fits this budget: a feed-forward transformer that predicts the controls of a differentiable
source--filter vocoder, with no neural upsampling network \citep{nhv,tinyvoca}. Three
obstacles stand between such a design and the requirements above. The
first is that the same weights must hold the pronunciation of eight languages and the timbre of 88 readers, most of
whom have less than half an hour of speech, while no reader was recorded in two languages; nothing in the data
shows the model a voice crossing a language border. The second is that a model whose attention sees the whole
sentence gives a different result when it receives only the first words, so that the audio a listener hears depends
on how the text happened to arrive. The third is that a vocoder without an upsampling network cannot add detail
of its own: every property of the sound has to be present in a few hundred numbers per frame predicted by a small
network, and such a network returns smooth averages. On real recordings this last obstacle made low voices sound
robotic although the usual objective measures were good.

We address these obstacles with three methodological contributions. First, as in multilingual systems that give
speaker and language separate embeddings \citep{zhang2019learning}, we represent a condition as the sum
of a row of a voice table and a row of a language table, and show that in a model of this size a voice recorded in
one language reads the other seven without new weights and without bilingual data; for unseen speakers the voice
row is replaced by projections of a speaker embedding, and a training stage that needs no recordings pulls the
cloned voice to its speaker in the languages the speaker never recorded, with two frozen speaker networks as
judges, a speaker consistency loss \citep{xin2021crosslingual,yourtts} applied to speech for which no recording exists (Sections~\ref{sec:model}, \ref{sec:shared} and~\ref{sec:clone}). Second, we restrict attention and convolutions to the current chunk of words and the
past, in training (with chunk borders drawn at random) and in use (chunks of three words), so that the same
weights serve streaming and whole-utterance synthesis and the two outputs differ only by a residual at least
59\,dB below the signal (Section~\ref{sec:stream}). Third, we locate the robotic quality, one stage of
the model at a time, in an over-smoothed spectral envelope predicted by the acoustic stack, and reduce it inside
training with losses that match the temporal spread of pitch and of cepstral coefficients to that of the
recording; we also report a loss that moved its own measure and changed nothing audible
(Sections~\ref{sec:training} and~\ref{sec:robotic}). Beyond these we measure two ways to a new voice, zero-shot
cloning from a speaker embedding and fine-tuning on seconds to minutes of speech in one language
(Sections~\ref{sec:clone} and~\ref{sec:finetune}).

\begin{figure}[t]
\centering
\includegraphics[width=\linewidth]{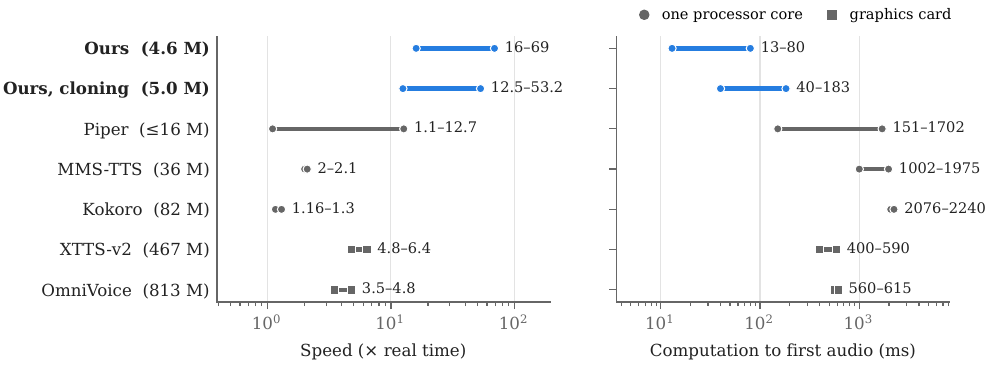}
\caption{Speed and computation time to the first audio of our two models and of the systems we compare with (parameters in brackets). For the cloning model and for the other systems, which need the whole sentence, the time is that of a sentence. Bars span the languages; our models and the three small systems run on one processor core, the two cloning systems on a graphics card.}
\label{fig:systems}
\end{figure}

The resulting system is a TTS model of 4.6 million parameters (18.5\,MB) for eight languages and 88 voices, with a
variant of 5.0 million parameters for voice cloning. It is trained on 123 hours of freely licensed recordings. The
released model was reached in stages while the recipe was developed; a single run with the final recipe from
random weights, 3.4 hours on one graphics card, reproduces its word error and speaker similarity. We compare it, on
the same test sentences and with the same recogniser and speaker-verification network, with three small systems
and two large cloning systems;
Table~\ref{tab:summary} and Figure~\ref{fig:systems} summarise the comparison.

\begin{table}[t]
\centering
\caption{Performance at a glance. Speed and computation time are for one processor core unless a graphics card
(GPU) is named, and span the languages. ``First audio'' is the time to the first audio for our fixed-voice model, which
takes its text word by word, and the time for the whole sentence for all other rows. Word error: mean over the
languages of our eight that the system supports; pooled over the common sentences for the fixed voices, and with
each sentence's error capped at one for the cloning test set (Section~\ref{sec:measures}).}
\label{tab:summary}
\footnotesize
\setlength{\tabcolsep}{3.5pt}
\begin{tabular}{lrcccc}
\toprule
System & Param. & Languages & Speed & First audio & Word error (\%), \\
 & (M) & (of 8) & ($\times$ real time) & (ms) & theirs / ours \\
\midrule
\multicolumn{6}{l}{\emph{Fixed voices}} \\
Ours & 4.6 & 8 & 16--69 & 13--80 & 2.4 \\
Piper, medium voices & $\le$16$^{\S}$ & 7 & 1.1--13 & 150--1\,700 & 3.2 / 2.3 \\
MMS-TTS & 36$^{\ddagger}$ & 6 & 2.0 & 1\,000--2\,000 & 9.2 / 2.4 \\
Kokoro & 82 & 2$^{\dagger}$ & 1.2 & 2\,100 & 1.9 / 1.5 \\
\midrule
\multicolumn{6}{l}{\emph{Voice cloning from one sample}} \\
Ours & 5.0$^{\P}$ & 8 & 12--53 & 40--183 & 2.5 \\
Ours, voice pulled across languages & 5.0$^{\P}$ & 8 & 12--53 & 40--183 & 3.7 \\
XTTS-v2 (GPU) & 467$^{\ast}$ & 7 & 4.8--6.4 & 400--590 & 3.8 / 2.4 \\
OmniVoice (GPU) & 813$^{\ast}$ & 8 & 3.5--4.8 & 560--615 & 8.3 / 2.5 \\
\bottomrule
\end{tabular}

\smallskip
{\footnotesize $^{\dagger}$ the two languages we could run in our environment, of the four it shares with us;
its Mandarin error is the capped measure. $^{\ddagger}$ per language.
$^{\P}$ without the speaker-verification network that turns the sample into an embedding once per voice
(Section~\ref{sec:clone}).
$^{\S}$ no official count; bound from the size of the model file.
$^{\ast}$ our count of the loaded
checkpoint, tokenizer and vocoder included. Word error ``theirs / ours'' is over the languages the system has; for
the cloning systems ``ours'' is the first of our two rows, and the second has 3.1 on the seven languages of XTTS-v2.}
\end{table}

The model reaches a mean word error rate of 2.4\,\% over the eight languages, from 0.8\,\% for Spanish to 5.1\,\%
for Arabic. On the same sentences this is lower than the error of Piper by 0.9 points on average (95\,\% bootstrap interval
\ci{0.4}{1.4}; all intervals in this paper are of this kind) and
of MMS-TTS by 6.7 points \ci{5.7}{7.7} (4.4 without Arabic, whose test text has no vowel marks and which MMS-TTS
reads without a diacritiser), and it does not differ from that of Kokoro in English. On one processor
core the model synthesises 16--69 times faster than real time, and sixteen cores give 384 times real time in
total. When text arrives word by word, the first audio is ready after 13--32\,ms of computation (about 80\,ms in Arabic, whose text needs a
diacritisation model), against 150\,ms to 2.1\,s for the small baselines, which need the whole sentence. A model trained
without the restriction to chunks has the same word error and speaker similarity and a predicted naturalness 0.19
higher on a five-point scale. Every one of the 88 voices reads every language: over all voices, a voice recorded in another language has a word
error 0.4 points \ci{0.2}{0.6} above that of the voices of the language, whether it has ten minutes of recordings
or twenty hours, and voices with at least half an hour of recordings remain the nearest of the 88 to their reader
in 85--99\,\% of the clips in foreign languages. Voices with about one hour of speech
are as similar to their reader as voices with ten or twenty hours; voices with only a few minutes are less similar
but equally intelligible.

The size of the model shows most in the voice of an unseen speaker. From one English sample of 7--13 seconds the
cloning variant reads all eight languages with a word error of 2.5\,\% (XTTS-v2 3.8\,\% on its seven languages,
OmniVoice 8.3\,\%; each sentence's error capped at one) at 12--53 times real time on one core, but its speaker similarity is 0.38 in English and 0.24
in the other languages, against 0.57 and 0.47 for XTTS-v2 and 0.59 and 0.55 for OmniVoice. Pulling the cloned voice
to its speaker in the languages the speaker never recorded raises the similarity in those languages to 0.40, the
same as in English, and the margin over other speakers from 0.13 to 0.21, for 1.2 points of word error, which stays below that of both large systems; with one speaker
network as the judge instead of two the gain was 0.015. Fine-tuning is the other way to a closer voice, and it acts where pulling does not: with one minute of a new
speaker's speech and four minutes of training on one graphics card, similarity in English is 0.10 above that of the
pulled model, while in the seven languages the speaker never recorded the pulled model, from one sample, stays 0.09
above the fine-tuned voice. Word error was the same
before and after the repair of the robotic quality and speaker similarity moved by 0.02, whereas a learned
predictor of naturalness rose by 0.23 on its five-point scale; we therefore report all three measures. The code, the recipes for every experiment and the model are released.

The remainder of the paper is organised as follows. Section~\ref{sec:related} reviews small, multilingual,
cloning and streaming systems. Section~\ref{sec:model} describes the model and its training, and
Section~\ref{sec:data} the data and the test sets. Section~\ref{sec:experiments} reports the experiments, and
Section~\ref{sec:robotic} the diagnosis and repair of the robotic quality. Section~\ref{sec:limits} discusses the
limitations and the ethical considerations, and Section~\ref{sec:conclusion} concludes. \appref{app:repro} gives the full training recipe and \appref{app:more} the long
tables.

\IfFileExists{related.tex}{\section{Related Work}
\label{sec:related}

The work touches five lines of research: small models, multilingual models, voice cloning and adaptation,
source--filter vocoders with their over-smoothing problem, and streaming synthesis.

\paragraph{Small and efficient TTS.}
Non-autoregressive models that predict duration, pitch and energy explicitly \citep{fastspeech,fastspeech2,fastpitch} made fast parallel synthesis possible, and later work reduced their size.
LightSpeech uses architecture search to shrink a FastSpeech~2 model from 27\,M to 1.8\,M parameters \citep{lightspeech}. %
EfficientSpeech generates mel-spectrograms with 266\,k parameters \citep{efficientspeech}, %
Nix-TTS distils an end-to-end teacher into 5.23\,M parameters \citep{nixtts}, %
and LE2E is an end-to-end model with 3.71\,M parameters \citep{le2e}; %
see also \citep{speedyspeech,portaspeech,matchatts,kawamura2023mbistft}.
Several widely used systems have no paper.
eSpeak~NG \citep{espeakng} is a formant synthesiser without a neural network that covers more than a hundred languages in a few megabytes, with speech that is clear but less natural than that of systems built from recordings.
Piper \citep{piper} distributes one VITS \citep{vits} model per voice, and MeloTTS \citep{melotts} one model per language for six languages, fast enough for a processor.
Kokoro \citep{kokoro} has 82\,M parameters and, by its model card, a StyleTTS~2 architecture \citep{styletts2}. %
KittenTTS \citep{kittentts} ships models of 7.2\,M parameters, one per language. %
tiny-voca \citep{tinyvoca}, the open implementation we started from, has 4.5\,M parameters and two English voices; its documentation lists no other language, no voice cloning and no streaming. %
Recent preprints run under one million parameters on a microcontroller \citep{sanotts} %
or distil Kokoro into an 8\,M single-voice model \citep{paradee}. %
SupertonicTTS (44\,M), Pocket TTS (100\,M) and M5-TTS (a 50\,M language model plus a codec) are one size class above \citep{supertonic,calm,m5tts}. %
A parameter count near five million is therefore not new; we study how many capabilities one model of this size can hold at once.

\paragraph{Multilingual and cross-lingual TTS.}
\citet{zhang2019learning} showed that a Tacotron-based model with phonemic input and an adversarial loss can speak a language in the voice of a speaker who never recorded it, without bilingual training data.
Later systems share one model across more languages and speakers \citep{nekvinda2020,latorre2021,xin2021crosslingual}.
MMS covers 1\,107 languages with a separate VITS model for each \citep{mms}. %
Zero-shot systems put several languages in one model: YourTTS \citep{yourtts}, VALL-E~X \citep{vallex}, XTTS with 16 languages \citep{xtts}, %
and OmniVoice with more than 600 languages and 581\,k hours of training data \citep{omnivoice}. %
The last two are about a hundred times larger than our model: the XTTS paper gives 443\,M parameters for its GPT-2 component alone, the OmniVoice paper 0.8\,B in total. %
We train a small model from scratch on freely licensed corpora \citep{librittsr,fleursr,ljspeech,thorsten,siwis,clartts}; every voice of its shared table can read every language. %
Cross-lingual similarity scores need care: \citet{nam2023} report that most speaker recognition systems fail to recognise the same speaker across languages.

\paragraph{Zero-shot cloning and adaptation by fine-tuning.}
\citet{jia2018sv2tts} condition a synthesiser on the embedding of a speaker-verification network \citep[later encoders:][]{xvector,ecapa,wavlm}.
Large systems clone from a short prompt: VALL-E needs three seconds after training on 60\,k hours \citep{valle}, %
and F5-TTS, XTTS and OmniVoice are zero-shot as well \citep{f5tts,xtts,omnivoice}.
A speaker consistency loss has been used for cross-lingual speaker adaptation \citep{xin2021crosslingual}, and YourTTS adds one to its training: a frozen speaker encoder compares the generated speech with the recording of the same utterance \citep{yourtts}. %
We apply a loss of this kind to speech that has no recording, a cloned voice in a language its speaker never recorded, and find that one speaker encoder as the judge is not enough and that two of different architecture are (Section~\ref{sec:clone}).
\citet{arik2018cloning} found that fine-tuning gives better naturalness and similarity than a speaker encoder, which needs less time and memory.
AdaSpeech needs only about 5\,k speaker-specific parameters \citep{adaspeech}; %
YourTTS is fine-tuned with less than one minute of speech \citep{yourtts}; %
and in XTTS about ten minutes per speaker raise cross-lingual speaker similarity from 0.585 to 0.717 \citep{xtts}. %
The closest earlier study of our fine-tuning question is \citet{himawan2020}.
They adapt a feed-forward acoustic model with a WORLD vocoder, trained on four languages, to a new speaker with 26 or 45 minutes of speech in one language. %
All hidden layers are updated, and each adapted model is evaluated in one other language, by listening tests with two bilingual speakers. %
\citet{falai2025} adapt a 2\,M-parameter model with adapters, using about ten hours of the target speaker. %
Our experiment uses ten seconds to twenty minutes of English speech per speaker, adapts the acoustic layers and the vocoder of a multilingual model of five million parameters, and measures speaker similarity and intelligibility in all eight languages after adaptation (Section~\ref{sec:finetune}).

\paragraph{Source-filter vocoders and over-smoothing.}
DDSP \citep{ddsp} made classical synthesis elements differentiable, and neural source-filter models pass a sine-based excitation through a neural filter \citep{nsf2019,nsf2020,hnnsf}.
The neural homomorphic vocoder filters an impulse train and noise with time-varying filters whose complex cepstra a network predicts, and is trained with multi-resolution spectral and adversarial losses \citep{nhv}. %
Our vocoder has this design, with the discriminators of HiFi-GAN and UnivNet \citep{hifigan,univnet}. %
Related designs include \citep{yoshimura2023melcep,sawsing,golf}; \citet{hayes2024ddsp} give a review.
\citet{agrawal2024ddsp} train an acoustic model jointly with a digital signal processing (DSP) vocoder without learnable parameters, and note that DSP vocoders often lose quality because they receive over-smoothed acoustic predictions. %
The problem is old: in synthesis based on hidden Markov models the generated parameter trajectories are too smooth and the speech sounds muffled, and \citet{toda2007gv} added the global variance of the trajectory to the generation criterion, as a penalty against reduced variance \citep{toda2005gv}. %
Later work restored the natural variance by post-processing \citep{silen2012gv}, used postfilters on the modulation spectrum \citep{takamichi2016ms}, or added an adversarial loss \citep{saito2018gan}. %
For neural non-autoregressive models, \citet{ren2022oversmooth} relate over-smoothed mel-spectrograms to the gap between the complexity of the data and the capacity of the modelling method.
We meet the same effect in the predicted cepstral envelope and in pitch, and correct it with training losses that match the spread of these parameters to that of recordings.

\paragraph{Streaming and incremental TTS.}
\citet{ma2020incremental} start to synthesise the first word after receiving the first two, and \citet{stephenson2020} found that a two-word lookahead still gives lower quality than the full sentence; \citet{saeki2021} replace the missing context with words predicted by a language model.
\citet{ellinas2020} stream an autoregressive model with an LPCNet vocoder on a processor, and Incremental FastPitch produces mel chunks from a parallel model \citep{incrementalfastpitch}.
Systems built for language-model output take text as it arrives: LLM2Speech \citep{dekel2024}, LLMVoX with 30\,M parameters \citep{llmvox}, %
delayed-streams modelling \citep{dsm2025}, and VoXtream, which speaks from the first word with a delay of 102\,ms on a graphics card \citep{voxtream}. %
\citet{yoneyama2025streaming} analyse streaming vocoders on a processor.
Restricting attention to chunks whose borders are drawn at random in training is the dynamic-chunk training of streaming speech recognition \citep{u2,emformer}, and CosyVoice~2 uses chunk-aware streaming in a large synthesis model \citep{cosyvoice2}.
We test the same word-by-word input with a non-autoregressive model of about five million parameters on one processor core.
}{\section{Related Work}\todo{related work}}
\section{Model}
\label{sec:model}

The model is a feed-forward transformer that predicts the controls of a differentiable source--filter
synthesiser \citep{nhv,tinyvoca}. There is no neural upsampling network; an oscillator driven by the
predicted pitch supplies the periodicity, and the network predicts only slowly varying spectral envelopes.
Figure~\ref{fig:model} shows the parts; Table~\ref{tab:params} gives their sizes.

Five parts of the design carry the requirements of this work, and each is described below. The text front end
covers eight languages in one inventory of symbols, with stress levels that also carry tone and pitch accent. A
condition is the sum of a row of a voice table and a row of a language table, and for cloning a speaker embedding
takes the place of the voice row. Attention and convolutions see only the current chunk of words and the past,
which makes streaming possible. The spectral envelope of the vocoder has 200 cepstral coefficients, a number
that Section~\ref{sec:robotic} found necessary for the vocoder alone to reproduce low voices. Finally, training uses losses
that match statistics of the output to those of the recording, and training targets cleaned of pitch-tracker
errors (Sections~\ref{sec:training} and~\ref{sec:data}).

\definecolor{cText}{HTML}{257DE0}
\definecolor{cFrame}{HTML}{F47230}
\definecolor{cVoc}{HTML}{00B894}
\definecolor{cInk}{HTML}{222222}
\definecolor{cSoft}{HTML}{666666}
\begin{figure}[t]
\centering
\resizebox{\linewidth}{!}{%
\begin{tikzpicture}[font=\footnotesize, >={Latex[length=1.8mm]},
  blk/.style={draw=#1!70!black, fill=#1!10, rounded corners=2.5pt, line width=0.5pt, minimum height=9.5mm, minimum width=25mm, align=center, text=cInk},
  sig/.style={align=center, font=\scriptsize, text=cSoft},
  io/.style={align=center, font=\footnotesize, text=cInk},
  arr/.style={->, line width=0.55pt, draw=cInk},
  cond/.style={->, line width=0.5pt, draw=cSoft, densely dashed}]
\node[io] (text) at (0,0) {phonemes\\+ stress};
\node[blk=cText] (enc) at (3.0,0) {\textbf{Encoder}\\{\scriptsize 4 blocks $\cdot$ 1.59\,M}};
\node[blk=cText] (dur) at (6.7,0) {\textbf{Duration predictor}\\{\scriptsize 0.12\,M}};
\node[sig] (rep) at (10.6,0) {repeat each phoneme\\by its duration};
\node[blk=cFrame] (pro) at (10.6,-2.75) {\textbf{Prosody stack}\\{\scriptsize 2 blocks $\cdot$ 0.80\,M}};
\node[blk=cFrame] (aco) at (6.2,-2.75) {\textbf{Acoustic stack}\\{\scriptsize 5 blocks $\cdot$ 1.99\,M}};
\node[draw=cVoc!70!black, fill=cVoc!8, rounded corners=2.5pt, line width=0.5pt, minimum width=44mm, minimum height=17mm] (voc) at (0.85,-2.75) {};
\node[font=\footnotesize, text=cInk, anchor=south west, inner sep=1.5pt] at (voc.north west) {\textbf{Source--filter vocoder} {\scriptsize $\cdot$ 0.05\,M}};
\node[draw=cVoc!70!black, fill=white, rounded corners=1.5pt, font=\scriptsize, minimum width=17mm, minimum height=5.5mm] (pulse) at (1.95,-3.1) {pulse train};
\node[draw=cVoc!70!black, fill=white, rounded corners=1.5pt, font=\scriptsize, minimum width=17mm, minimum height=5.5mm] (noise) at (1.95,-2.4) {white noise};
\node[draw=cVoc!70!black, fill=white, rounded corners=1.5pt, font=\scriptsize, minimum width=12mm, minimum height=5.5mm] (hf) at (-0.25,-3.1) {filter};
\node[draw=cVoc!70!black, fill=white, rounded corners=1.5pt, font=\scriptsize, minimum width=12mm, minimum height=5.5mm] (nf) at (-0.25,-2.4) {filter};
\node[circle, draw=cInk, inner sep=0.6pt, font=\scriptsize] (sum) at (-1.95,-2.75) {$+$};
\node[io] (wav) at (-3.35,-2.75) {24\,kHz\\waveform};
\node[draw=cSoft, fill=black!4, rounded corners=2.5pt, line width=0.5pt, align=center, minimum height=8mm, text=cInk] (voice) at (6.2,1.7)
  {voice row $+$ language row \quad {\scriptsize\textcolor{cSoft}{or, for cloning, projections of a speaker embedding}}};
\draw[arr] (text) -- (enc);
\draw[arr] (enc) -- (dur);
\draw[arr] (dur) -- (rep);
\draw[arr] (rep) -- (pro);
\draw[arr] (pro) -- node[sig, above] {pitch, voicing,\\[-1pt]energy} (aco);
\draw[arr] (aco.west) -- node[sig, above] {cepstral\\[-1pt]envelopes} (voc.east |- aco.west);
\draw[arr] (pulse) -- (hf); \draw[arr] (noise) -- (nf);
\draw[arr] (hf.west) -| (sum.south); \draw[arr] (nf.west) -| (sum.north);
\draw[arr] (sum) -- (wav);
\draw[arr, draw=cFrame!80!black] (pro.south) |- node[sig, below, pos=0.75] {the predicted pitch drives the oscillator} (4.0,-4.25) -| (pulse.south);
\draw[cond] (voice.south -| enc) -- (enc.north);
\draw[cond] (voice.east) -| ([xshift=6mm]pro.east) -- (pro.east);
\draw[cond] (voice.south -| aco) -- (aco.north);
\node[sig, anchor=north west] at ([yshift=-1pt]enc.south west) {\textcolor{cText!80!black}{phoneme rate}};
\node[sig, anchor=north east] at ([yshift=-1pt]pro.south east) {\textcolor{cFrame!80!black}{frame rate, 10.7\,ms}};
\end{tikzpicture}}
\caption{The model (4.6\,M parameters). Blue: phoneme rate. Orange: frame rate. Green: the vocoder, which has no neural
upsampling network: the network predicts two cepstral envelopes per frame, and an oscillator at the predicted pitch
supplies the periodicity. The dashed lines carry the voice. A table voice enters at the phoneme level, together
with the row of the language table, and at the frame level; the line into the acoustic stack is used only by the
cloning variant, whose three inputs are projections of a speaker embedding.}
\label{fig:model}
\end{figure}
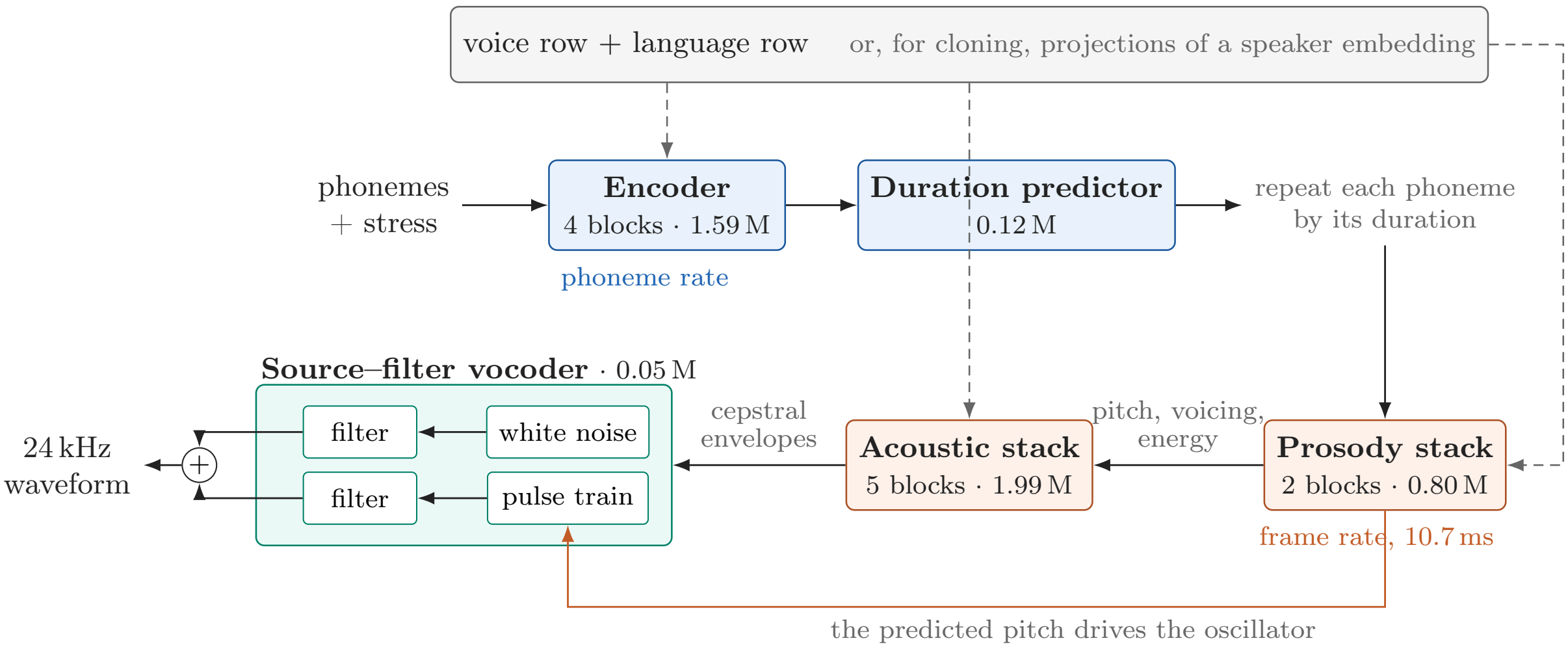

\begin{figure}[t]
\centering
\begin{tikzpicture}[font=\footnotesize, >={Latex[length=1.8mm]},
  w/.style={draw=#1!70!black, fill=#1!12, minimum width=11mm, minimum height=6mm, inner sep=1pt, font=\scriptsize, text=cInk},
  a/.style={draw=#1!70!black, fill=#1!12, minimum width=33mm, minimum height=6mm, inner sep=1pt, font=\scriptsize, text=cInk},
  sig/.style={font=\scriptsize, text=cSoft, align=center}]
\foreach \i/\word/\col in {0/Could/cText, 1/you/cText, 2/tell/cText, 3/me/cFrame, 4/where/cFrame, 5/the/cFrame, 6/station/cVoc, 7/is/cVoc, 8/?/cVoc}
  \node[w=\col] (w\i) at (\i*1.1, 0) {\word};
\node[a=cText] (a0) at (1.1,-1.7) {audio of chunk 1};
\node[a=cFrame] (a1) at (4.4,-1.7) {audio of chunk 2};
\node[a=cVoc] (a2) at (7.7,-1.7) {audio of chunk 3};
\node[sig, anchor=east] at (-0.8,0) {text, arriving\\word by word};
\node[sig, anchor=east] at (-0.8,-1.7) {audio, sent as soon\\as it is computed};
\draw[->, line width=0.55pt, draw=cInk] (a0.north |- w1.south) -- (a0.north);
\draw[->, line width=0.55pt, draw=cInk] (a1.north |- w4.south) -- (a1.north);
\draw[->, line width=0.55pt, draw=cInk] (a2.north |- w7.south) -- (a2.north);
\draw[->, line width=0.5pt, draw=cSoft, densely dashed] (w1.south) -- (a1.north west);
\draw[->, line width=0.5pt, draw=cSoft, densely dashed] (w1.south) to[bend right=6] (a2.north west);
\draw[->, line width=0.5pt, draw=cSoft, densely dashed] (w4.south) -- (a2.north west);
\draw[decorate, decoration={brace, amplitude=3pt}, draw=cSoft] (w0.north west) -- node[sig, above=3pt] {chunk 1} (w2.north east);
\draw[decorate, decoration={brace, amplitude=3pt}, draw=cSoft] (w3.north west) -- node[sig, above=3pt] {chunk 2} (w5.north east);
\draw[decorate, decoration={brace, amplitude=3pt}, draw=cSoft] (w6.north west) -- node[sig, above=3pt] {chunk 3} (w8.north east);
\draw[->, draw=cSoft, line width=0.4pt] (-0.5,-2.45) -- node[sig, below] {time} (9.5,-2.45);
\end{tikzpicture}
\caption{Streaming. A chunk of three words is computed from itself (solid arrows) and from what earlier chunks left
behind (dashed); it never waits for later words. The joined audio matches the audio of the whole sentence computed
with the same chunk borders (Section~\ref{sec:stream}), so the model can start speaking while a language model is still writing.}
\label{fig:stream}
\end{figure}
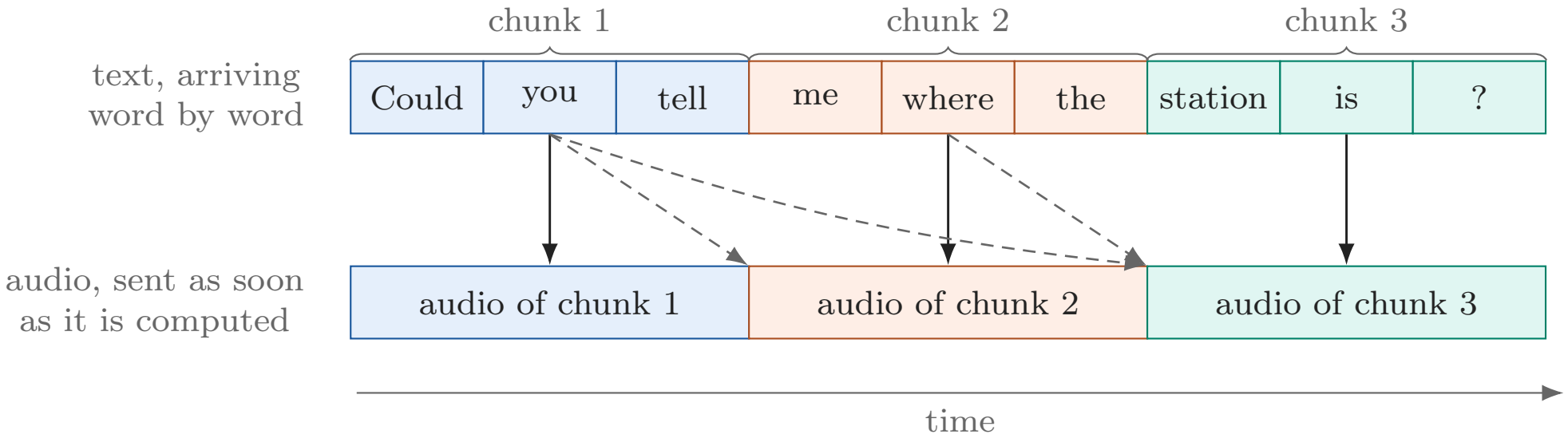

\paragraph{Text.}
Every language has its own converter from text to phonemes: a pronunciation dictionary \citep{cmudict} with a small model and rules for English
\citep{dizione}, hand-written rules for Serbian and Spanish, a stress model \citep{silerostress} followed by rules for
Russian, a diacritisation model \citep{catt} followed by rules for Arabic, a dictionary \citep{mfa} with compound splitting
and spelling rules for German, gruut \citep{gruut} for French and pypinyin \citep{pypinyin} for Mandarin. All languages share
one inventory of 151 symbols; a sound that two languages have in common has one symbol. Each phoneme also carries
one of 13 stress levels, which hold English stress, Mandarin tone and the four Serbian pitch accents with their
length. The accents are read from a dictionary of 1.8 million word forms that we compiled for this work: the forms
are those of the srLex inflectional lexicon \citep{srlex}, and the accent of a form is taken from Wiktionary
\citep{wiktextract} where it is listed there and is otherwise predicted from spelling, lemma and morphological tag,
with a classifier of the accent in speech as a second source; the dictionary has not been verified by hand and is released with the model.

\paragraph{Encoder, durations, prosody, acoustic stack.}
All three stacks use the same block: self-attention with four heads and rotary positions \citep{roformer}, then
a depthwise convolution of width 7 and a feed-forward layer of 640 units, at 192 channels. The encoder (four
blocks) reads the phonemes. A small convolutional predictor gives the duration of every phoneme and decides, for
every word boundary and punctuation mark, whether a pause follows and how long it is. The encoder output is
repeated by the durations, an embedding of the position of a frame inside its phoneme is added, and the prosody
stack (two blocks) predicts three values per frame: log pitch, voicing and energy. The predicted pitch passes
through a fixed causal triangular filter of seven frames inside the model, which removes a frame-to-frame zigzag
(Section~\ref{sec:pitchpath}); in streaming its six past values are carried from chunk to chunk. The acoustic stack (five blocks) takes the prosody stack's output together with
these three values and produces the controls of the vocoder. Frames are 256 samples (10.7\,ms) at 24\,kHz.

\paragraph{Vocoder.}
The harmonic branch is a band-limited pulse train at the predicted pitch, filtered in the short-time Fourier
domain (window 512, hop 128) by a per-frame filter given as a complex cepstrum with 200 causal and 16 anticausal
coefficients; the noise branch is white noise filtered by a 32-coefficient cepstrum (window 256, hop 64).
This is the design of the neural homomorphic vocoder \citep{nhv}.
The vocoder has 49\,022 parameters: two linear layers that map the acoustic stack's output to the cepstra and to
a few gains per frame.
Section~\ref{sec:robotic} explains why the harmonic filter needs 200 causal coefficients and not 80.

\paragraph{Voice and language.}
The model has a voice table and a language table; a condition is a pair (voice, language), so a voice recorded
in one language can be asked to read any other without new weights. A voice of the table (a \emph{table voice};
the fixed voices of Table~\ref{tab:summary}) enters twice: its row is added
to the phoneme embeddings together with the row of the language, and a second row of the voice is added to the
frames before the prosody stack. The language enters at the phoneme level only.
For cloning, the two voice rows are replaced by projections of a 512-dimensional speaker embedding (the x-vector
of a WavLM speaker-verification model \citep{wavlm}), and a third projection of it is added before the acoustic
stack. The three projections share nothing and each has one hidden layer of 176 units, a width chosen so that the
cloning model stays under five million parameters (4\,984\,531); the speaker-verification network itself is not
counted (Section~\ref{sec:clone}).

\paragraph{Streaming.}
In use the text is cut into chunks of three words. A phoneme attends to, and is convolved with, only its own chunk and
everything before it; frames likewise. The same weights therefore serve both modes, and the audio of the chunks,
joined, matches the audio of the whole utterance with the same chunk borders (Figure~\ref{fig:stream},
Section~\ref{sec:stream}). In training the borders are drawn at random: every word start opens a new chunk with
a probability that is itself drawn for each utterance between 0.15 and 0.8, so that the model meets chunks from
about one to about seven words and any chunking can be used afterwards. This is the dynamic-chunk training known
from streaming speech recognition \citep{u2,emformer}, applied to every attention and convolution of a
synthesiser. The audio runs three frames behind the phonemes, because the vocoder
needs the pitch of the next frame and half a synthesis window.

\begin{table}[t]
\centering
\caption{Parameters of the table-voice model (88 voices, 8 languages) and of the cloning model. The voice tables of the
cloning model have one more row, which stands for a cloned voice. The speaker-verification network that produces the
speaker embedding is not part of either model.}
\label{tab:params}
\begin{tabular}{lrr}
\toprule
Part & Table voices & Cloning \\
\midrule
Phoneme, stress and language embeddings & 33\,024 & 33\,024 \\
Encoder (4 blocks) & 1\,588\,864 & 1\,588\,864 \\
Duration predictor & 123\,906 & 123\,906 \\
Prosody stack (2 blocks), heads, frame positions & 796\,739 & 796\,739 \\
Acoustic stack (5 blocks) & 1\,985\,984 & 1\,985\,984 \\
Vocoder & 49\,022 & 49\,022 \\
Voice tables & 33\,792 & 34\,176 \\
Speaker-embedding projections & -- & 372\,816 \\
\midrule
Total & 4\,611\,331 & 4\,984\,531 \\
\bottomrule
\end{tabular}
\end{table}

\subsection{Training}
\label{sec:training}

The model is trained end to end from random weights with recorded durations (from forced alignment,
Section~\ref{sec:data}) and, at the start, recorded prosody as input to the acoustic stack; the share of recorded
prosody is one for the first 3\,000 steps and falls to zero over the next 7\,000. The oscillator follows the
recorded pitch throughout training, because the waveform target does. The losses are: squared error on the
logarithm of the durations and a binary cross-entropy on whether a pause is present; L1 on pitch and energy and
cross-entropy on voicing; an L1 loss on a mel spectrogram predicted by an auxiliary linear layer from the output
of the acoustic stack, which is dropped after training; multi-resolution spectral \citep{parallelwavegan} and mel
losses on the waveform; and, from step 8\,000,
least-squares adversarial and feature-matching losses with five period discriminators (periods 2, 3, 5, 7, 11)
\citep{hifigan} and three spectrogram discriminators (windows 512, 1024, 2048) \citep{univnet}, which see two
windows of 8\,192 samples per utterance; the discriminators are used in training only (2.68 million parameters
together).
We use AdamW ($\beta=(0.8, 0.99)$, weight decay 0.01), batches of 9\,000 frames, gradient clipping at norm 10, and
a learning rate of $3\cdot10^{-4}$ after a warm-up of 1\,000 steps that decays continuously with a half-life of
300\,000 steps, on one graphics card. One run of 60\,000 steps takes 3.4 hours (Section~\ref{sec:cost});
\appref{app:repro} gives the weights of the losses.

\paragraph{Statistic-matching losses.}
A small regression model averages: its pitch curves are flatter and its spectral envelopes smoother than those of
recordings (Section~\ref{sec:robotic}). We add three losses that compare a statistic of an utterance with the same
statistic of its recording, in the spirit of global variance \citep{toda2007gv}. The \emph{pitch movement} loss
compares the standard deviation of the 25-frame moving average of log pitch over voiced frames. The \emph{envelope
spread} loss takes, for each cepstral coefficient between 0.27 and 3.3\,ms of the log spectrum up to 7.5\,kHz, the
standard deviation over the voiced frames of the utterance, and penalises the mean absolute difference of the
logarithms of these deviations. The \emph{pulse shape} loss compares, in four frequency bands, the ratio of
standard deviation to mean of the 1\,ms amplitude envelope inside 30\,ms windows, that is, how peaked the sound is
inside a pitch period.
All three are computed on the generated waveform or on predicted pitch and need no extra network.

\paragraph{Pulling a cloned voice across languages.}
Every reader of the cloning data was recorded in English only, so that the losses above never show the model a
cloned voice in one of the other seven languages, and a cloning model trained with them alone keeps less of the
reader when the language changes (Section~\ref{sec:clone}). We therefore add a stage of 10\,000 steps in which the
missing examples are made inside training. A sentence of a table voice in one of the seven other languages is
synthesised a second time, with the durations of its recording and with the speaker embedding of a randomly drawn
cloned reader in place of the voice rows. No recording of that reader saying that sentence exists, so this second
output is not compared with a waveform but judged by frozen networks. Two speaker-verification networks, the WavLM
network that also supplies the embeddings \citep{wavlm} and an ECAPA-TDNN \citep{ecapa} of a different
architecture, each pull the embedding of the output towards the mean embedding of the reader's own recordings (one
minus the cosine similarity). A phoneme recogniser \citep{xu2022phoneme} holds the content: since the durations are
those of the recording, the output and the recording of the same sentence by the table voice are aligned, and the
loss is the divergence, frame by frame, between the phoneme probabilities the recogniser gives for the two. A last
term keeps the long-term spectrum in place: the energy in ten bands, relative to their mean, may not move by more
than 2\,dB from that of the model before this stage speaking the same sentence in the same voice. Each term is
scaled so that the norm of its gradient at the waveform is a fixed multiple of that of the reconstruction losses:
0.3 for each speaker network, 2 for the content and 1 for the spectrum; the reconstructed clips of the cloned
readers are pulled to their reader by the first network in the same way. Two speaker networks are used because one
is not enough: the output then satisfies the network that judges it without becoming more similar to the reader for
networks that did not (Section~\ref{sec:clone}).

\section{Data}
\label{sec:data}

\begin{figure}[t]
\centering
\includegraphics[width=0.6\linewidth]{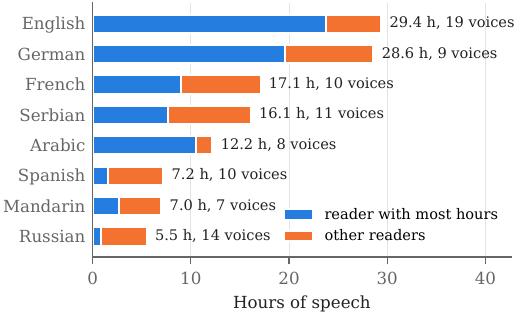}
\caption{Training speech by language: the reader with most hours and all other readers of that language.}
\label{fig:data}
\end{figure}

\paragraph{Freely licensed recordings.}
The released model is trained only on recordings whose licence allows redistribution and training without a
non-commercial clause (Table~\ref{tab:data}, Figure~\ref{fig:data}). Five readers have many hours: LJSpeech \citep{ljspeech} for English,
Thorsten \citep{thorsten} for German, SIWIS \citep{siwis} for French, ClArTTS \citep{clartts} for Arabic and one
Serbian reader \citep{serbiansingle}.
The other 83 voices come from FLEURS-R \citep{fleursr}, the only source we found that has recordings of human
readers at 24\,kHz in all eight languages; it is FLEURS \citep{fleurs} passed through a speech-restoration model
\citep{miipher}, so that its band above 8\,kHz is generated, as is that of LibriTTS-R. We use its training and
development parts. FLEURS-R gives no reader labels, so we group its clips by voice: clips of one language and
gender are clustered on ECAPA-TDNN speaker embeddings \citep{ecapa} (average linkage, cosine cut of 0.5), and a
group with at least 100 clips becomes a voice. After the limit on clip length and the alignment filter described
below, the median voice has 23 minutes of speech, and the smallest keeps 43 seconds (7 clips).
We found no clean read Serbian corpus of ten hours at 22\,kHz or more, and no Mandarin single-reader corpus with a
confirmed free licence; Spanish, Russian and Mandarin therefore rest entirely on FLEURS-R readers, most of whom
have less than an hour of speech (Table~\ref{tab:voices}), and Serbian on one reader with 7.7 hours and ten such
readers.

\begin{table}[t]
\centering
\caption{Training data of the table-voice model after alignment and filtering: 123.2 hours, 70\,620 clips, 88 voices.}
\label{tab:data}
\begin{tabular}{llrr}
\toprule
Language & Sources & Voices & Hours \\
\midrule
English & LJSpeech, FLEURS-R & 19 & 29.4 \\
German & Thorsten, FLEURS-R & 9 & 28.6 \\
French & SIWIS, FLEURS-R & 10 & 17.1 \\
Serbian & one reader, FLEURS-R & 11 & 16.1 \\
Arabic & ClArTTS, FLEURS-R & 8 & 12.2 \\
Spanish & FLEURS-R & 10 & 7.2 \\
Mandarin & FLEURS-R & 7 & 7.0 \\
Russian & FLEURS-R & 14 & 5.5 \\
\bottomrule
\end{tabular}
\end{table}

\paragraph{From recordings to training examples.}
Clips of up to 20 seconds are scaled to a common peak, pitch is tracked with pYIN \citep{pyin}, and every clip is
aligned with its phonemes by a multilingual wav2vec\,2.0 phoneme recogniser trained with connectionist temporal
classification (CTC) on eSpeak phoneme labels
(\texttt{wav2vec2-lv-60-espeak-cv-ft}) \citep{wav2vec2,xu2022phoneme}. For languages whose sounds
the recogniser labels differently, a phoneme is scored with the summed probability of several close labels.
A clip is dropped when a phoneme is implausibly long, when a vowel is not voiced, or when the alignment score is
low. Of 75\,050 clips, 4.7\,\% were dropped; the share is below 4\,\% for English, French, German and Spanish, 4--7\,\%
for Serbian and Arabic, and much higher for Russian (19\,\%) and Mandarin (26\,\%) (Table~\ref{tab:reject}; the
thresholds are in the released configuration).
Three further steps proved necessary on real recordings (Section~\ref{sec:robotic}): pitch inside pauses is set to
unvoiced, a few frames at the edges of every clip are trimmed, and pitch values further than 0.55 in log pitch (9.5 semitones) from the
median of the clip, typically octave errors of the tracker, count with a tenth of the weight in the pitch loss.

\paragraph{Cloning data.}
The cloning model is trained on the 88 table voices and on 1\,135 readers of LibriTTS-R \citep{librittsr}
(38\,168 clips, 56.7 hours). A training clip is never conditioned on its own recording: it gets the mean speaker embedding of one to six other
clips of the same reader, which is what the model meets in use (a reference that says something else).

\paragraph{Test sets.}
\emph{Common sentences}: 100 everyday sentences per language from Tatoeba \citep{tatoeba} (5--14 words, or 8--28 characters for
Mandarin; no digits or abbreviations), the same for every system.
\emph{Cloning}: 60 readers of the LibriTTS-R development and test sets, none seen in training, each with an English
reference of 7--13 seconds and three sentences in each of the eight languages (1\,440 utterances).

\section{Experiments}
\label{sec:experiments}

The experiments follow the requirements stated in the introduction. After the measures
(Section~\ref{sec:measures}) we report intelligibility in the eight languages (Section~\ref{sec:langs}) and a
comparison with small systems on the same sentences (Section~\ref{sec:small}). We then examine
voices that read languages they have no recordings in, and the amount of speech a voice needs
(Section~\ref{sec:shared}), followed by streaming, delay and speed (Section~\ref{sec:stream}). The last three parts
concern new voices and cost: zero-shot cloning against two large systems (Section~\ref{sec:clone}), fine-tuning on
seconds to minutes of speech (Section~\ref{sec:finetune}), and the cost of training (Section~\ref{sec:cost}).
All numbers are for the released model trained on free recordings unless another model is named.

\subsection{Measures}
\label{sec:measures}

\paragraph{Intelligibility.}
Every clip is transcribed by Whisper large-v3 \citep{whisper} with the language given. Reference and transcript
are normalised in the same way (lower case, no punctuation, Serbian Cyrillic written in Latin, Arabic without
vowel marks and with one spelling of alif, ya and ta marbuta, traditional Chinese characters written as
simplified), and we report the word error rate (character error rate for Mandarin) \emph{pooled} over the
sentences of a language: all errors divided by all reference words.
The recogniser sometimes repeats a phrase many times in one transcript, which can move the pooled rate of a
language by several points; where systems are compared we therefore also give the \emph{capped} rate, the mean
over sentences of each sentence's own error rate cut at one. The two are different averages, so the capped rate of
a system can be the higher of the two. Intervals are 95\,\% percentile bootstrap intervals \citep{bisani2004}
with 5\,000 resamples of the sentences, or of the readers where a test has several sentences per reader;
differences between two systems are computed on the same sentences and the same resamples. Intervals for single
languages are not adjusted for the number of languages and systems compared (the procedure of \citet{holm1979}, for example, would do so). We call a difference in one language
reliable when its interval excludes zero, as a description; the claims of the paper rest on the means over
languages. Forty of the hundred common sentences of a language were also read during development; on the sixty
that were not, the mean word error of the released model is 2.26\,\% \ci{1.69}{2.88}, against 2.37\,\% on all
hundred, and the differences to the other systems keep their sign and size (Section~\ref{sec:small}).

\paragraph{Speaker similarity.}
Cosine similarity between speaker-verification embeddings of a generated clip and of real recordings of the
target speaker. The network is a ResNet \citep{villalba2020} trained on VoxCeleb \citep{voxceleb1,voxceleb2}, in
the SpeechBrain release \citep{speechbrain}; it is used in no training here. We also report how often the target
is the nearest of all candidate speakers, and the similarity to \emph{other} speakers, because a model can raise
similarity to everyone at once. The target differs between experiments: the mean embedding of real recordings of
the voice for table voices (Section~\ref{sec:shared}), one other recording of the reader in the cloning test
(Section~\ref{sec:clone}), and the mean of twelve held-out recordings in the fine-tuning experiment
(Section~\ref{sec:finetune}); values are comparable within an experiment only. Speaker networks are sensitive to
the language spoken \citep{nam2023}, so part of any drop in similarity when a voice changes language belongs to
the measure and not to the synthesis.

\paragraph{Predicted naturalness.}
The score of UTMOS \citep{utmos} (the strong learner of the UTMOS22 system), a network that predicts the mean
opinion score of a clip on a scale from one to five. It was trained on English listening tests and its level is not calibrated for the other languages; we
therefore use it for paired differences between systems on the same sentences, and give its level for recordings
next to that of the systems (Table~\ref{tab:utmos}).

\paragraph{Speed.}
Speed as a multiple of real time (seconds of audio per second of computation) and computation time to the first
audio, on one core of a Xeon Platinum 8480C processor with the text fed word by word. Systems without word-by-word
input are timed on the whole sentence. We did not measure on a phone, in a browser or on an embedded processor.

\subsection{Intelligibility in eight languages}
\label{sec:langs}

\begin{figure}[t]
\centering
\includegraphics[width=\linewidth]{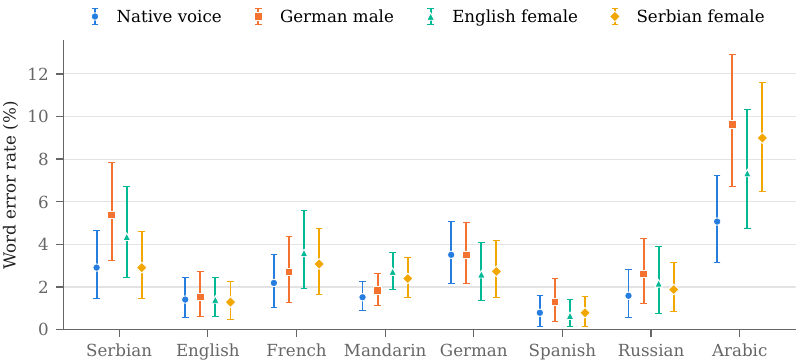}
\caption{Word error rate by language for the native voice and for three voices that read all eight languages, with 95\,\% bootstrap intervals (the numbers of Table~\ref{tab:wer}).}
\label{fig:wer}
\end{figure}

We first test whether a model of 4.6 million parameters, trained from scratch on 123 hours of free recordings of
mixed quality, is intelligible in all eight languages.
Table~\ref{tab:wer} (first row) and Figure~\ref{fig:wer} give the error when each language is read by the voice with
most recordings in that language. The mean over languages is 2.37\,\% \ci{1.92}{2.84}. Spanish is lowest (0.8\,\%) and Arabic highest
(5.1\,\%). With 100 sentences the interval of one language is one to two points wide either way, so differences of
one point between languages cannot be claimed. The predicted naturalness of these clips is 3.48 on average, against
3.49 for recordings of the same eight voices; by language the difference runs from $-0.29$ (French) to $+0.14$
(Mandarin, Table~\ref{tab:utmos}).

\begin{table}[t]
\centering
\caption{Word error rate (\%; Mandarin: characters) on 100 common sentences per language, with 95\,\% bootstrap
intervals. ``Native'': the voice with most recordings in that language. The other rows: one voice reads all
eight languages; it has recordings only in the language marked $\ast$ (German male: Thorsten; English female:
LJSpeech; Serbian female: the single Serbian reader).}
\label{tab:wer}
\setlength{\tabcolsep}{2.2pt}
\small
\begin{tabular}{lccccccccc}
\toprule
Voice & sr & en & fr & zh & de & es & ru & ar & mean \\
\midrule
Native & 2.9 & 1.4 & 2.2 & 1.5 & 3.5 & 0.8 & 1.6 & 5.1 & 2.37 \\
 & \ci{1.5}{4.6} & \ci{0.6}{2.4} & \ci{1.0}{3.5} & \ci{0.9}{2.2} & \ci{2.2}{5.1} & \ci{0.1}{1.6} & \ci{0.6}{2.8} & \ci{3.2}{7.2} & \ci{1.92}{2.84} \\
German male & 5.4 & 1.5 & 2.7 & 1.9 & 3.5$^\ast$ & 1.3 & 2.6 & 9.6 & 3.57 \\
 & \ci{3.3}{7.8} & \ci{0.6}{2.7} & \ci{1.3}{4.4} & \ci{1.1}{2.6} & \ci{2.2}{5.0} & \ci{0.4}{2.4} & \ci{1.2}{4.3} & \ci{6.7}{12.9} & \ci{2.98}{4.21} \\
English female & 4.4 & 1.4$^\ast$ & 3.6 & 2.7 & 2.6 & 0.7 & 2.2 & 7.3 & 3.11 \\
 & \ci{2.5}{6.7} & \ci{0.6}{2.4} & \ci{1.9}{5.6} & \ci{1.9}{3.6} & \ci{1.4}{4.1} & \ci{0.1}{1.4} & \ci{0.8}{3.9} & \ci{4.8}{10.3} & \ci{2.54}{3.74} \\
Serbian female & 2.9$^\ast$ & 1.3 & 3.1 & 2.4 & 2.7 & 0.8 & 1.9 & 9.0 & 3.01 \\
 & \ci{1.5}{4.6} & \ci{0.5}{2.3} & \ci{1.7}{4.8} & \ci{1.5}{3.4} & \ci{1.5}{4.2} & \ci{0.1}{1.6} & \ci{0.8}{3.1} & \ci{6.5}{11.6} & \ci{2.50}{3.53} \\
\bottomrule
\end{tabular}
\end{table}

\subsection{Comparison with small systems}
\label{sec:small}

Table~\ref{tab:small} places the model next to three small systems. Piper \citep{piper} and MMS-TTS \citep{mms}
have one model per language. Kokoro \citep{kokoro} is one model of 82 million parameters with voices in nine
languages, four of them among ours; in our environment we could run it in English and Mandarin. All systems read
the same 100 sentences per language and are scored by the same recogniser. Paired on sentences,
Piper's error is higher than ours by 0.92 points on average over its seven languages \ci{0.43}{1.43}; per language
the difference is reliable for Spanish ($+1.2$), Mandarin ($+2.0$) and Arabic ($+2.1$) and within the interval for
English, French, German and Russian. The French and German voices of Piper are trained on the same recordings as
ours (SIWIS and Thorsten), and there the two systems do not differ ($+0.1$ and $+0.8$, both within the interval);
the advantage lies in languages where the data differ. MMS-TTS is higher by 6.73 points on average
\ci{5.74}{7.73} and in every one of its six languages (Spanish at the edge, $+1.2$ \ci{0.0}{2.5}). Its Arabic
error of 23.5\,\% is not a like-for-like figure, because the test sentences are written without vowel marks and
MMS-TTS has no diacritiser of its own, while our front end has one; without Arabic the difference is 4.38 points \ci{3.50}{5.31}.
Kokoro in English does not differ from ours ($+0.3$ \ci{-0.5}{1.2}); its pooled Mandarin error is dominated by
recogniser loops, and with the capped measure it does not differ either ($+0.6$ \ci{-0.9}{2.9}).
On the sixty sentences not read during development the differences are $+0.84$ \ci{0.15}{1.53} for Piper and
$+6.90$ \ci{5.60}{8.24} for MMS-TTS.
None of the three has a Serbian voice\footnote{Piper lists a voice under the code \texttt{sr\_RS}
(\texttt{serbski\_institut}); its recordings are Lower Sorbian, a West Slavic language of Germany, from the
Sorbian Institute.}, and our model is the fastest; the margin in time to first audio comes from word-by-word
input, which the baselines do not have.

Predicted naturalness orders the systems the other way. Paired on sentences, Piper is rated 0.13 above our model
\ci{0.11}{0.15}, MMS-TTS 0.15 \ci{0.12}{0.17} and Kokoro 0.32 \ci{0.28}{0.36}, with differences in both directions
by language: our model is 0.61 above Piper in Spanish and 0.58 below it in Russian. The recordings behind the
voices explain part of this but not all: in German, where both systems are trained on the same reader, the two are
rated alike (3.38 and 3.36), while in French, also on the same reader, Piper is rated 0.26 above our model and at
the level of the recordings (3.49, 3.23 and 3.52).

\begin{table}[t]
\centering
\caption{Small systems on the common sentences, one processor core. Our model is one file for all languages and
voices; Piper and MMS-TTS have one model per language, and Kokoro is one model, run here in two of its languages.}
\label{tab:small}
\setlength{\tabcolsep}{3.5pt}
\small
\begin{tabular}{lrcccccccccc}
\toprule
 & Param. & \multicolumn{8}{c}{Word error rate (\%)} & Speed & First audio \\
System & (M) & sr & en & fr & zh & de & es & ru & ar & ($\times$ real time) & (ms) \\
\midrule
Piper (medium voices) & $\le$16 & -- & 1.5 & 2.3 & 3.5 & 4.3 & 2.0 & 1.7 & 7.2 & 10--13$^{a}$ & 150--230$^{a,b}$ \\
Kokoro & 82 & -- & 1.7 & -- & 2.1$^{c}$ & -- & -- & -- & -- & 1.2 & 2\,100$^{b}$ \\
MMS-TTS & 36.3 & -- & 8.4 & 5.9 & -- & 6.6 & 2.0 & 8.6 & 23.5 & 2.0 & 1\,000--2\,000$^{b}$ \\
Ours & 4.6 & 2.9 & 1.4 & 2.2 & 1.5 & 3.5 & 0.8 & 1.6 & 5.1 & 16--69 & 13--32$^{d}$ \\
\bottomrule
\end{tabular}

\smallskip
{\footnotesize $^{a}$ Arabic: 1.1$\times$ and 1.7\,s (diacritisation model). $^{b}$ whole sentence; no word-by-word
input. $^{c}$ error capped at one per sentence. $^{d}$ Arabic: about 80\,ms.}
\end{table}

\subsection{Any voice in any language}
\label{sec:shared}

A voice has recordings in one language only. This section tests whether, with separate voice and language tables,
it can read the other seven languages, and at what cost: first for three voices on 100 sentences per language,
then for all 88 voices.

\paragraph{Cost of a foreign voice.}
No recordings of the same person in two languages exist in the training data, so nothing teaches the transfer
directly; what the model has to go on is the separation of voice and language in its input (we did not train a
model with one embedding per pair of voice and language for comparison). Table~\ref{tab:wer} gives the error for
three voices with many recordings and Table~\ref{tab:gap} the paired difference to the native voice. Over the
seven languages foreign to the voice the cost is $+0.7$ to $+1.4$ points on average. Per language it is reliably
above zero only for Arabic (all three voices, $+2.3$ to $+4.6$), Serbian (the German and the English voice) and
Mandarin (the English voice); in the other cases the interval of the difference contains zero, for French and
for Mandarin with the Serbian voice only narrowly.

\begin{table}[t]
\centering
\caption{Cost of a foreign voice: word error of the voice minus word error of the native voice on the same
sentences (percentage points, 95\,\% paired bootstrap interval). The mean is over the seven languages foreign to
the voice; a cell without an interval has no difference in any sentence.}
\label{tab:gap}
\setlength{\tabcolsep}{3pt}
\small
\begin{tabular}{lccccccccc}
\toprule
Voice & sr & en & fr & zh & de & es & ru & ar & mean \\
\midrule
German male & $+2.5$ & $+0.1$ & $+0.5$ & $+0.3$ & -- & $+0.5$ & $+1.0$ & $+4.6$ & $+1.36$ \\
 & \ci{0.6}{4.7} & \ci{-0.8}{1.0} & \ci{-0.6}{1.8} & \ci{-0.4}{1.1} & & \ci{0.0}{1.2} & \ci{-0.3}{2.4} & \ci{2.3}{7.2} & \ci{0.83}{1.93} \\
English female & $+1.5$ & -- & $+1.4$ & $+1.2$ & $-0.9$ & $-0.1$ & $+0.6$ & $+2.3$ & $+0.84$ \\
 & \ci{0.2}{3.1} & & \ci{0.0}{3.0} & \ci{0.4}{2.1} & \ci{-2.0}{0.0} & \ci{-0.4}{0.0} & \ci{-0.8}{2.0} & \ci{0.7}{4.0} & \ci{0.37}{1.31} \\
Serbian female & -- & $-0.1$ & $+0.9$ & $+0.9$ & $-0.8$ & $0.0$ & $+0.3$ & $+3.9$ & $+0.73$ \\
 & & \ci{-0.4}{0.0} & \ci{-0.1}{2.0} & \ci{0.0}{1.9} & \ci{-1.9}{0.3} & & \ci{-0.9}{1.6} & \ci{2.1}{6.0} & \ci{0.32}{1.16} \\
\bottomrule
\end{tabular}
\end{table}

\paragraph{Speaker identity across languages.}
Table~\ref{tab:sim} compares the generated clips with real recordings of the reader. Held-out real recordings score
0.837 against their own reader. In its own language a voice reaches 0.65--0.74; in the other seven languages
0.47--0.71. Among 88 voices the right one is the nearest for every clip except in French (91\,\% and 97\,\% for two
voices) and Mandarin (99\,\% for one). The voice is kept, with a measurable loss, and the loss is largest for the
voice whose own language is English. The 95\,\% bootstrap interval of every
cell of Table~\ref{tab:sim} is within $\pm0.013$ of its value, so the drops are well outside the noise of the
measurement; how much of a drop is the speaker network's own reaction to the language we cannot separate
(Section~\ref{sec:measures}).

\begin{table}[t]
\centering
\caption{Similarity of generated speech to real recordings of the same reader (cosine of speaker embeddings; real
held-out recordings: 0.837). $\ast$ marks the language the voice was recorded in.}
\label{tab:sim}
\setlength{\tabcolsep}{4pt}
\small
\begin{tabular}{lcccccccc}
\toprule
Voice & sr & en & fr & zh & de & es & ru & ar \\
\midrule
German male & 0.617 & 0.622 & 0.589 & 0.595 & 0.671$^\ast$ & 0.575 & 0.617 & 0.607 \\
English female & 0.521 & 0.649$^\ast$ & 0.465 & 0.496 & 0.546 & 0.550 & 0.519 & 0.543 \\
Serbian female & 0.736$^\ast$ & 0.590 & 0.591 & 0.629 & 0.656 & 0.667 & 0.713 & 0.673 \\
\bottomrule
\end{tabular}
\end{table}

\begin{figure}[t]
\centering
\includegraphics[width=\linewidth]{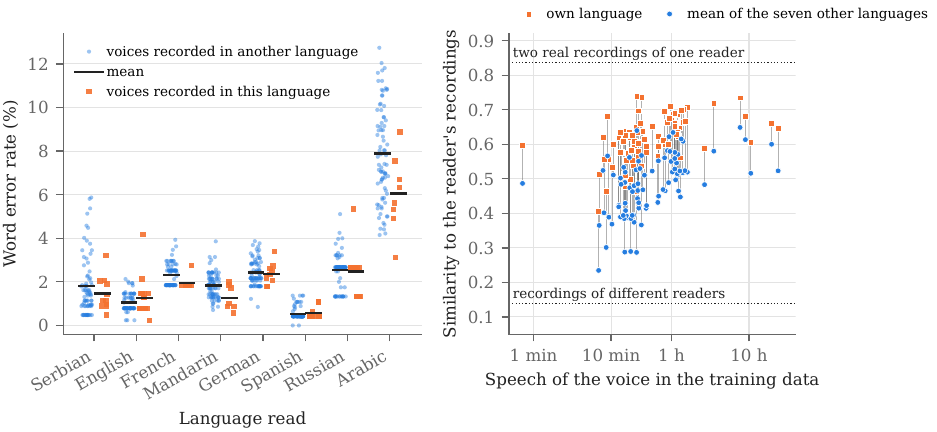}
\caption{Every one of the 88 voices in every language (30 sentences per pair). Left: word error by language read,
for the voices recorded in another language and for the voices recorded in that language (per-sentence error
capped at 1; Mandarin: characters). Right: similarity of the generated clips to real recordings of the reader, in
the voice's own language and on average in the other seven, against the amount of speech of the voice.}
\label{fig:voicesall}
\end{figure}

\paragraph{All 88 voices in all eight languages.}
The three voices above have the most recordings and could be the favourable case. We therefore let every one of
the 88 voices read 30 sentences in each of the eight languages, 704 pairs of voice and language, on sentences that
were not looked at while the model was developed (Figure~\ref{fig:voicesall}), and compare, for each language
read, the voices recorded in another language with the voices recorded in that language. Averaged over the eight
languages, a voice from another language has a word error of 2.55\,\% against 2.18\,\% for the voices of the
language, a cost of $+0.37$ points \ci{0.17}{0.58} (voices resampled; the sentences are the same for all voices).
The cost is reliably above zero for Arabic ($+1.8$ \ci{0.6}{3.1}), Mandarin ($+0.6$ \ci{0.1}{1.0}) and French
($+0.4$ \ci{0.2}{0.6}) and not for the other five languages. Outside Arabic, only 5 of the 536 pairs of a voice and
a foreign language exceed 5\,\%, the highest being 5.9\,\%; in Arabic the foreign voices reach 12.7\,\%, against
6.1\,\% on average for the Arabic voices. The error of a voice in foreign languages is unrelated to the amount of
its speech ($\rho=0.01$): a reader with ten minutes of recordings reads a foreign language as intelligibly as one
with twenty hours. The cost here is lower than in Table~\ref{tab:gap} because the reference there is the single
voice with most recordings in each language and here all voices of the language; Table~\ref{tab:voicesall} gives
the numbers by language.

The identity of the voice is kept in every case, to a degree that depends on the amount of speech. The
similarity to the reader's recordings falls from 0.61 in the voice's own language to 0.48 on average in the other
seven (a drop of 0.13 \ci{0.13}{0.14}), against 0.14 between recordings of different readers; in all 616 pairs of
a voice and a foreign language the clips are closer to their own reader than to the other readers on average. The
stricter test, whether the own reader is the nearest of the 88, is passed by 98.6\,\% of the clips in the voice's
own language and by 71\,\% in the foreign languages (chance: 1.1\,\%). This share grows with the amount of speech
($\rho=0.54$ \ci{0.36}{0.68}): it is 99\,\% for the six voices with more than three hours, 85\,\% for the 31
voices with between half an hour and three hours, and 58\,\% for the 51 voices with less than half an hour,
among which ten voices fall below 20\,\%. Reading a foreign language intelligibly is thus a property of the whole
voice table, whereas remaining recognisably the same person in a foreign language needs about half an hour of
recordings of the voice.

\begin{figure}[t]
\centering
\includegraphics[width=\linewidth]{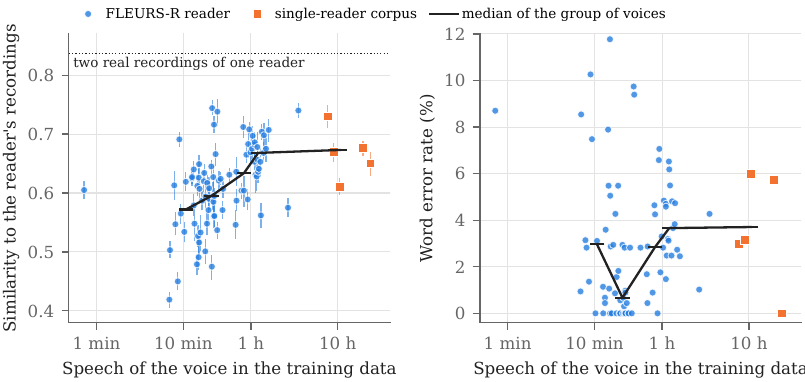}
\caption{Each of the 88 voices against the amount of its speech in the training data. Left: similarity of 30
generated clips to real recordings of the reader, with 95\,\% intervals. Right: word error on the same clips
(per-sentence error capped at 1). The line joins the medians of the voices with less than 15 minutes, 15--30
minutes, 30--60 minutes, 1--3 hours and more than 3 hours.}
\label{fig:voices}
\end{figure}

\paragraph{Amount of speech per voice.}
The 88 voices have between 43 seconds and 24 hours of speech, so the voice table itself shows how much speech a
voice needs
(Figure~\ref{fig:voices}; every voice reads 30 of the common sentences in its own language, per-voice numbers in
Table~\ref{tab:voices}). Similarity to the reader grows with the amount of speech (Spearman $\rho=0.57$
\ci{0.40}{0.70} over voices): the median is 0.57 for the 18 voices with less than 15 minutes, 0.60 for 15--30
minutes, 0.63 for 30--60 minutes, and 0.67 both for one to three hours and for the six voices with more. In this
set the voices with about one hour are thus at the level of the readers with ten or twenty hours, and the five
voices below 0.5 all have 21 minutes or less. This is a comparison across voices and not an experiment: the amount
of speech goes together with the source (the voices with many hours are studio readers), with the language and
with the quality of our grouping of clips into voices, and the five voices below 0.5 are all male. Even small
voices stay distinct: on the thirty sentences of this test the right reader is the nearest of the 88 for 98.2\,\% of all clips and for every clip of 69
voices; the worst case is a Mandarin voice with 9 minutes (73\,\%). The voice with 43 seconds (7 clips) scores 0.60
and is the nearest in all its clips. Since the FLEURS-R voices were themselves defined by grouping clips with a
speaker network of the same family (Section~\ref{sec:data}), part of this distinctness is built into the
definition of a voice.
Word error shows no dependence on the amount of speech of the voice ($\rho=0.16$ \ci{-0.06}{0.37}; $-0.11$
\ci{-0.34}{0.13} after subtracting the median of the language), which fits a model in which pronunciation is
learned from all readers of a language together and only the timbre from the voice's own recordings.

\subsection{Streaming and speed}
\label{sec:stream}

This section tests whether the model can speak while the text is still arriving without changing what it says,
and how soon and how fast it does so.

\paragraph{Equality of streamed and whole-utterance audio.}
Because every phoneme and frame sees only its own chunk of three words and the past, the audio of a chunk can be
computed as soon as its words are known. We check that the chunks, joined, match the whole utterance synthesised at
once with the same borders: the difference between the two waveforms lies 77.5\,dB and 59.5\,dB below the signal
for the two voices tested. Durations are identical and the same noise is used in both passes. The residual comes
from floating-point arithmetic carried out in another order and accumulated over the utterance; on an earlier
model of the same design, two runs of the stream that differed only in the number of threads already differed at
83--87\,dB below the signal. A chunk that lacks its context differs by far more.

\paragraph{Delay and speed.}
Table~\ref{tab:stream} gives speed and delay on one core. French and Arabic are slower, which we attribute to their
text front ends (a dictionary lookup and a diacritisation model) and not to the network, since the network is the
same for all languages.
Table~\ref{tab:streamfull} in the appendix gives the 95th percentile of the delay (21--50\,ms; Arabic 135--146\,ms)
and the word error of the streamed audio.
The first audio waits for the first chunk of words; the times here do not include that wait, which in practice
is the larger part of the delay: a language model that writes ten words per second supplies the first three words
after 0.3\,s.

\begin{table}[t]
\centering
\caption{Streaming on one processor core, text fed word by word, 40 sentences per language: speed ($\times$ real
time) for two voices and median computation time to the first audio.}
\label{tab:stream}
\setlength{\tabcolsep}{4pt}
\small
\begin{tabular}{lcccccccc}
\toprule
 & sr & en & fr & zh & de & es & ru & ar \\
\midrule
Speed, German male voice & 55 & 54 & 28 & 54 & 52 & 55 & 68 & 18 \\
Speed, English female voice & 62 & 64 & 30 & 69 & 62 & 64 & 58 & 16 \\
First audio (ms) & \multicolumn{7}{c}{13--32} & $\approx$80 \\
\bottomrule
\end{tabular}
\end{table}

\paragraph{Throughput and memory.}
The model file has 18.5\,MB. Running one process per core, the total speed is 39 times real time with one process
(all eight languages in turn), 143 with four, 251 with eight and 384 with sixteen, that is, close to linear up to
four cores and 61\,\% of linear at sixteen, while the median time to the first
audio stays between 22 and 39\,ms (Table~\ref{tab:capacity}). A process that has spoken all eight languages holds
1.2--1.4\,GB of memory, almost all of it the text front ends and their dictionaries; with Serbian only it holds
0.8\,GB and with English only 0.6\,GB.

\paragraph{Cost of streaming.}
To see what the restriction to chunks and the past costs, we trained the model once more from random weights with
the same data, recipe and number of steps, but with attention and convolutions over the whole sentence, one run
of each kind. The two models do not differ in mean word error or in speaker similarity. With native voices the whole-sentence model has a mean word error of 2.32\,\% \ci{1.86}{2.82}
and the streaming model 2.20\,\% \ci{1.76}{2.66}; the paired difference on the same sentences is $+0.12$ points
\ci{-0.20}{0.44}, an interval that still admits a difference of a fifth of the error in either direction (in
Mandarin alone the streaming model is the better one, by 1.0 point \ci{0.3}{1.8}). For the three voices that read all eight languages the differences are $-0.01$, $-0.10$ and
$+0.03$ points, each with an interval that contains zero, and the similarity of these voices to their readers in
their own language is the same within 0.01 (0.68, 0.64 and 0.73 against 0.69, 0.63 and 0.73). The predicted
naturalness, in contrast, is 0.19 higher for the whole-sentence model \ci{0.17}{0.20}, 3.58 against 3.39, with the
largest differences in Serbian, English and Spanish. In this pair of runs streaming therefore has no measurable
cost in intelligibility or speaker identity and a cost of 0.19 in predicted naturalness, which is larger than the
distance of our model to Piper on the same measure; we did not listen to the two models side by side.

\subsection{Zero-shot voice cloning}
\label{sec:clone}

This section measures how close a model of five million parameters comes to large cloning systems when the voice
is given only as a speaker embedding of a reference of 7--13 seconds. The embedding is computed once per voice by a
WavLM-based speaker-verification network \citep{wavlm} of about 95 million parameters, which is not part of the
synthesis and is not counted in the five million; what the synthesiser needs at run time are the 512 numbers of
the embedding.

The cloning model is branched from the table-voice model and trained for 60\,000 more steps with the voice table
replaced, for half of the examples, by projections of the speaker embedding. We report it in two forms: \emph{plain},
trained on recordings only, and \emph{pulled}, after 10\,000 further steps of the stage that speaks a cloned voice in
the languages its reader never recorded and pulls that speech to the reader with two frozen speaker networks
(Section~\ref{sec:training}). We compare with XTTS-v2 \citep{xtts}
(467\M) and OmniVoice \citep{omnivoice} (813\M) on the cloning test set: 60 unseen English-speaking readers, each asked
to speak all eight languages. Both baselines carry non-commercial licences and were run for measurement only.

\begin{table}[t]
\centering
\caption{Zero-shot cloning: 60 unseen readers $\times$ 8 languages $\times$ 3 sentences, English reference of
7--13\,s. ``Plain'' is our cloning model trained on recordings only, ``pulled'' the same model after the stage that
pulls a cloned voice to its reader in the languages the reader never recorded (Section~\ref{sec:training}).
Similarity is to another real recording of the reader (two real recordings of one reader: 0.775;
recordings of two different readers: 0.195). Times are for the synthesis of a whole sentence; for XTTS-v2
they include the encoding of the reference, which its interface repeats in every call, and for our models and
OmniVoice they do not. XTTS-v2 was not run in its streaming mode. ``Other languages'' are seven
for our models and OmniVoice and six for XTTS-v2.}
\label{tab:clone}
\small
\setlength{\tabcolsep}{5pt}
\begin{tabular}{lcccc}
\toprule
 & Ours, plain & Ours, pulled & XTTS-v2 & OmniVoice \\
\midrule
Parameters & \multicolumn{2}{c}{5.0\M} & 467\M & 813\M \\
Hardware & \multicolumn{2}{c}{one processor core} & graphics card & graphics card \\
Speed ($\times$ real time) & \multicolumn{2}{c}{12--53} & 4.8--6.4 & 3.5--4.8 \\
Time per sentence, median (ms) & \multicolumn{2}{c}{40--183} & 400--590 & 560--615 \\
Languages (of our 8) & \multicolumn{2}{c}{8} & 7 (no Serbian) & 8 \\
\midrule
Similarity, English & 0.384 & 0.402 & 0.569 & 0.591 \\
Similarity, other languages & 0.240 & 0.405 & 0.467 & 0.552 \\
Similarity to other readers & 0.111 & 0.198 & 0.135 & 0.139 \\
Own reader nearest of 60 (\%) & 22--38 & 30--43 & 87--95 & 97--100 \\
\bottomrule
\end{tabular}

\medskip
\setlength{\tabcolsep}{4pt}
\begin{tabular}{lcccccccc}
\toprule
Word error (\%, capped) & sr & en & fr & zh & de & es & ru & ar \\
\midrule
Ours, plain & 3.3 & 1.4 & 2.1 & 1.3 & 3.0 & 1.5 & 1.4 & 6.3 \\
Ours, pulled & 8.0 & 1.5 & 2.7 & 1.8 & 3.7 & 1.1 & 2.0 & 8.9 \\
XTTS-v2 & -- & 1.6 & 3.3 & 2.0 & 4.5 & 1.2 & 4.5 & 9.4 \\
OmniVoice & 17.0 & 1.2 & 4.1 & 7.4 & 2.6 & 3.3 & 3.7 & 26.7 \\
\bottomrule
\end{tabular}
\end{table}

In pronunciation the small model is ahead in both forms. Paired on the 180 utterances of a language, with readers
resampled, the word error of XTTS-v2 is higher than that of the plain model by 1.36 points on average over its seven
languages \ci{0.85}{1.88}; the difference is reliable for French ($+1.3$), German ($+1.5$), Russian ($+3.1$) and Arabic
($+3.1$) and within the interval for English, Mandarin and Spanish.
OmniVoice is higher by 5.70 points on average \ci{4.83}{6.60}: reliably in Serbian ($+13.7$), Arabic ($+20.4$),
Mandarin ($+6.0$), Russian and French, and not different in English, German and Spanish. The margin is largest
where the large models are weakest. The pulled model gives up part of this margin for its voice, as described
below, and keeps the rest: XTTS-v2 is higher than it by 0.69 points \ci{0.14}{1.25} and OmniVoice by 4.54 points
\ci{3.59}{5.50}.

Two reservations apply to this margin. The first is the text: the Arabic sentences are written without vowel
marks, which our front end restores with a diacritisation model, and Arabic and Serbian, the two languages in
which OmniVoice has by far its highest error, carry most of its mean. Without Arabic, XTTS-v2 is higher than the plain model by 1.07 points \ci{0.59}{1.59} and than the pulled
model by 0.72 \ci{0.21}{1.25}; without Arabic and Serbian, OmniVoice is higher by 1.92 points \ci{1.21}{2.68} and
by 1.57 \ci{0.83}{2.37}. The margin is smaller on the remaining six languages and does not vanish. The second
is that word error and similarity are not independent. A model that carries less of the reference voice has
less to disturb its pronunciation, and between our own two forms 0.165 of similarity in the other languages is
bought with 1.2 points of word error. The comparison is therefore one between operating points, lower error at
lower similarity, and not one of intelligibility at equal similarity.

The small model is also faster. On one processor core the cloning model, which is the same network in both forms,
is 12--53 times faster than real time and needs 40--183\,ms for a sentence; the large models run 3.5--6.4 times real time on a graphics card and need
400--615\,ms for a sentence. These times are for whole sentences, not for the first audio of a stream, and the
comparison of speed is one of hardware classes more than of like with like (Table~\ref{tab:clone}).

\begin{figure}[t]
\centering
\includegraphics[width=0.7\linewidth]{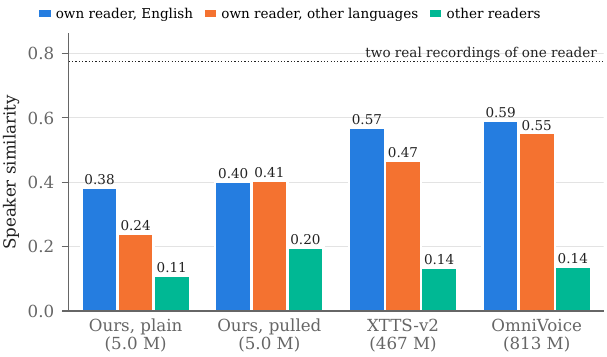}
\caption{Zero-shot cloning: similarity of the generated speech to the reader in English and in the other languages,
and to other readers, for our cloning model before and after the pulling stage and for the two large systems.}
\label{fig:clone}
\end{figure}

In the voice the small model is behind. By predicted naturalness XTTS-v2 is 0.13 above our plain model
\ci{0.11}{0.16} and OmniVoice 0.58 \ci{0.57}{0.60}. Similarity to the reader is also clearly lower for the plain
model: 0.384 in English and 0.240 on average in the other seven
languages, against 0.569 and 0.467 for XTTS-v2 (six other languages; ours on the same six: 0.239) and 0.591 and
0.552 for OmniVoice (Figure~\ref{fig:clone}). With the plain model the own reader is the nearest of the 60 for 22--38\,\% of the readers, the three clips of a
reader in a language taken together, and with the large systems for 87--100\,\%. All three systems lose
similarity when the language changes, and the plain model loses most. In the other languages its clips are only a
little nearer to the reader (0.240) than recordings of two different readers are to each other (0.195), where
XTTS-v2 and OmniVoice stay far above that level; the clips of the plain model are still about twice as near to
their own reader as to the other readers (0.11), and the own reader is the nearest of 60 for 22--32\,\% of the readers, against 1.7\,\% by
chance.
With a second speaker network (ECAPA-TDNN \citep{ecapa}) the picture is the same: 0.402 in English and 0.223 in
the other languages, against 0.216 for two different readers. The cloned speech is also duller than recordings: the
energy above 6\,kHz lies 35.9\,dB below the band up to 2\,kHz, against 25.9\,dB for the recordings of the test
readers.

The plain model loses its reader outside English because nothing in its training shows it a cloned voice in
another language. The pulling stage supplies exactly that, and it removes the loss. Paired by reader, similarity in
the seven other languages rises from 0.240 to 0.405 ($+0.165$ \ci{0.152}{0.177}) and in English from 0.384 to 0.402
($+0.018$ \ci{0.009}{0.027}), so that the cloned voice is as similar to its reader in a language the reader never
recorded as in English: the difference between the two is $+0.003$ \ci{-0.012}{0.018}, against $-0.144$ \ci{-0.157}{-0.131} for the
plain model, and XTTS-v2 and OmniVoice lose 0.10 and 0.04 on leaving English (Figure~\ref{fig:clone}). In the other
languages the pulled model reaches 86\,\% of the similarity of XTTS-v2 on the six languages they share and 73\,\%
of that of OmniVoice; in English it reaches 71\,\% and 68\,\%.
Not all of the rise belongs to the reader. Similarity to the other 59 readers rises as well, from 0.111 to 0.198:
the pulled speech has moved towards what the recordings of these readers have in common, and towards the one
reader beyond that. What tells the reader from the others is the margin between the two similarities. In the
other languages it grows from 0.129 to 0.207 ($+0.078$ \ci{0.066}{0.090}), to within 0.016
of the margin in English, which stays where it was (0.215 before and 0.223 after, a change of $+0.007$ with an
interval from zero to 0.016), and the own reader is the nearest of the 60 for 37\,\% of the readers instead of
26\,\% ($+10$ points \ci{3}{18}). In English the share is 32\,\% against 38\,\%, a difference within its interval
($-7$ points \ci{-15}{2}); counted clip by clip it is 37\,\% against 35\,\%. The large systems remain far ahead on
this count, with 87--100\,\%. Predicted naturalness falls by 0.06 \ci{0.05}{0.07} on its five-point scale, and the
energy above 6\,kHz lies 37.1\,dB below the band up to 2\,kHz, about one decibel lower than for the plain model.

The price is pronunciation. The word error of the pulled model is 1.17 points above that of the plain model
\ci{0.75}{1.57}, and most of the difference is Serbian ($+4.7$ \ci{2.6}{6.8}) and Arabic ($+2.6$ \ci{0.7}{4.6});
French and German rise by 0.6 and 0.7 points, reliably, and the other four languages stay within the interval.
Without Serbian the price is 0.67 points \ci{0.32}{1.04}. In the Serbian transcripts the new errors are single
sounds, often vowels heard as an English speaker would say them (\emph{lud} recognised as \emph{lord}): the only
target the judges have is the reader's English recordings, and they appear to pull some of the reader's
pronunciation along with the voice. We did not measure accent.

The second speaker network is what makes the stage work. With the first network as the only judge, at a gradient
equal to that of the reconstruction losses, the similarity it reports itself for the pulled sentences rose from
0.72 to 0.93 during the stage, while the evaluation network, which took no part in training, found a gain of 0.015 \ci{0.007}{0.023} in the
other languages and none in English ($-0.008$ \ci{-0.017}{0.001}); predicted naturalness fell by 0.14
\ci{0.14}{0.15} and word error rose by 0.55 points \ci{0.27}{0.84}. The model had learned to satisfy one network,
not to keep the voice. Adding the second network at a gradient of 0.3, with nothing else changed, gives $+0.188$
\ci{0.174}{0.201} in the other languages and $+0.031$ \ci{0.021}{0.041} in English by the same independent
network, leaves predicted naturalness where it was ($-0.001$ \ci{-0.011}{0.008}) and costs 1.75 points of word
error \ci{1.30}{2.23}. The model we report lowers the gradient of the first network to 0.3 as well, which keeps
0.165 of the 0.188 for two thirds of the cost (Serbian 8.0\,\% instead of 11.1\,\%;
Table~\ref{tab:clonefull}). The network that scores similarity took no part in training, but all three networks learned speaker
verification on VoxCeleb recordings \citep{voxceleb1,voxceleb2}: the scoring network and the second judge on the
same two parts of the corpus, and the first judge, after pre-training on other speech, on the first part. They are
therefore not independent, and some of a gain that the scoring network reports may be a gain in what networks
trained on these recordings have in common. The
margin over other readers and the share of readers found as the nearest are the stricter measures, and in the
languages the readers never recorded they move in the same direction.

The claim that can be supported is therefore that a synthesiser about one hundred times smaller than the large
systems speaks all eight languages from one sample with a lower word error than they do, in a voice that is as
similar to the sample in a language the reader never spoke as in English, at about 70\,\% of their similarity in
English and 73--86\,\% in the other languages. It is not cloning at the level of the large models, whose speech is
attributed to the right reader among 60 nearly always. We release both forms: the plain model where pronunciation
matters most, in Serbian above all, and the pulled model where the voice has to stay the same across languages.

\subsection{A new voice by fine-tuning}
\label{sec:finetune}

When a few seconds or minutes of a new speaker are available, the voice can be fine-tuned instead of cloned from
one sample. This section measures how much fine-tuning adds over zero-shot cloning, plain and pulled, and whether
the new voice carries over to the other languages.

The experiment uses twelve readers of the LibriTTS-R development and test sets, none seen in training and nine of
them also in the cloning test set, each with 12--22 minutes of English recordings. Starting from the released model we
fine-tune one voice per reader on 10\,s, 30\,s, 1\,min or all of the recordings, for 1\,000 steps (about four minutes
on one graphics card; unlike synthesis, fine-tuning was run on a graphics card only). It is the table-voice model of 4.6 million parameters
that is fine-tuned, not the cloning variant. The new voice takes the rows of the voice table from the table voice
nearest in pitch; they stay fixed, and one constant per language moves the predicted pitch to the reader's level, so that the new
voice keeps the rhythm and intonation of that table voice. The acoustic stack and the vocoder (2.04 of the 4.61 million
parameters) are trained with the losses of the main training, the adversarial ones included, at a learning rate
of $10^{-4}$. For the shorter amounts, clips of the reader are drawn at random until the stated duration is reached.

Similarity is scored with the same network as in Section~\ref{sec:clone}, which took no part in any training, but
against the mean embedding of twelve held-out recordings of the reader instead of one recording. The values are
therefore higher than in Table~\ref{tab:clone} for the same audio (one real recording scores 0.81 against the
reader's other eleven), and the zero-shot systems are scored again in this way on the nine common readers.

\begin{figure}[t]
\centering
\includegraphics[width=\linewidth]{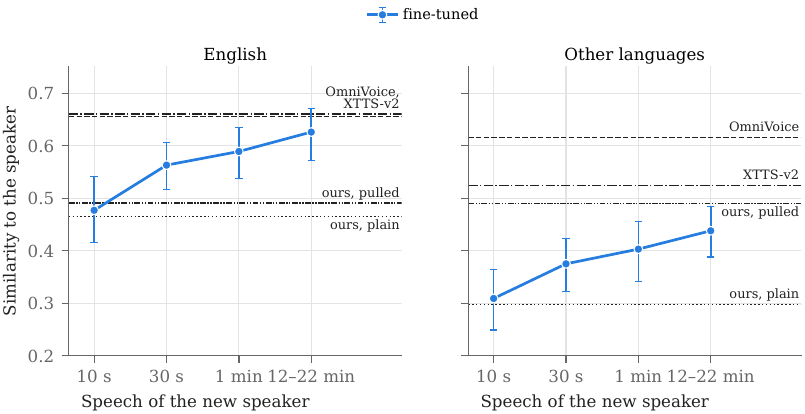}
\caption{A new voice by fine-tuning: similarity to the reader against the amount of the reader's speech, in
English (the language of the recordings) and in the other languages. Horizontal
lines: the zero-shot systems from one sample of the same nine readers, ours plain and pulled (XTTS-v2 has six of the
seven other languages).
Whiskers are 95\,\% intervals over readers.}
\label{fig:finetune}
\end{figure}

Figure~\ref{fig:finetune} shows the result; all numbers below are given as English / mean of the other languages.
On the nine common readers, zero-shot cloning gives 0.47 / 0.30 with our plain model and 0.49 / 0.49 with the pulled
one. Fine-tuning gives
0.48 / 0.31 from ten seconds of speech, 0.56 / 0.38 from thirty seconds, 0.59 / 0.40 from one minute and 0.63 / 0.44
from all recordings. Ten seconds are thus no better than one sample, one minute is 0.12 \ci{0.08}{0.17} / 0.11
\ci{0.08}{0.13} above plain zero-shot cloning of the same readers, and all recordings are 0.16 / 0.14 above it
(Table~\ref{tab:ft} gives all twelve readers by language; with nine or twelve readers a percentile interval is
somewhat too narrow).
From thirty seconds on, the reader is the nearest of the twelve in 94--100\,\% of the English clips and in
87--96\,\% of the clips in other languages.

Fine-tuning and pulling act on different languages. Fine-tuning hears the reader in English only and gains most
there: from thirty seconds on it is above the pulled model in English, by 0.07 \ci{0.03}{0.12} with thirty seconds,
0.10 \ci{0.07}{0.14} with one minute and 0.14 \ci{0.10}{0.17} with all recordings. In the languages the reader never
recorded the order is the opposite: the pulled model, from one sample and with no training for the reader, is 0.09
\ci{0.04}{0.13} above the voice fine-tuned on one minute and 0.05 \ci{0.01}{0.10} above the voice fine-tuned on all
12--22 minutes. A reader's English recordings teach the model the voice in English, and the pulling stage is what
carries a voice to the other languages.

Fine-tuning leaves the pronunciation of the model nearly intact. The voices fine-tuned on all recordings read the
100 test sentences of each language with a word error of 2.0\,\% in English and 4.5\,\% on average in the other
languages, about one point above an English table voice of the released model on the same sentences (1.4\,\% and
3.4\,\%; Table~\ref{tab:ftwer}).

For comparison, on the same readers the large systems XTTS-v2 and OmniVoice give 0.66 / 0.52 and 0.66 / 0.62 from
one sample. With one minute of speech our fine-tuned voices are 0.07 \ci{0.01}{0.13} below XTTS-v2 in English and
0.12 \ci{0.07}{0.18} below it in the other languages; with all recordings the English difference is within the
interval ($-0.03$ \ci{-0.10}{0.02}) and the other languages remain 0.09 below XTTS-v2 and 0.18 below OmniVoice.
A second speaker network (ECAPA-TDNN) is more favourable: with it the fine-tuned voices are above XTTS-v2 in English
from one minute on ($+0.08$) and level with it in the other languages. We report the less favourable network here
and both in Tables~\ref{tab:ft} and~\ref{tab:ftgaps}; nine readers and two networks that disagree do not support a
ranking against XTTS-v2 in English.

The price of fine-tuning is storage: a fine-tuned voice is no longer a row of the table but its own copy of the acoustic stack and vocoder,
about 8\,MB.

\subsection{Training cost}
\label{sec:cost}

\begin{figure}[t]
\centering
\includegraphics[width=\linewidth]{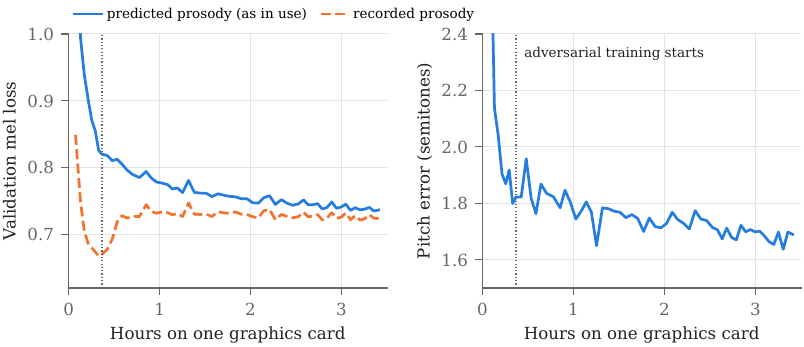}
\caption{One training run from random weights with the released recipe (60\,000 steps), measured on held-out clips
every 1\,000 steps. Left: mel loss of the output when the acoustic stack is given the predicted prosody and the
recorded prosody (durations and the pitch of the oscillator are the recorded ones in both). Right: error of the
predicted pitch.}
\label{fig:training}
\end{figure}

Finally, we measure how much computation the performance reported above costs.
The released checkpoint, on which every other result of this paper is measured, was reached in stages while the
recipe was being developed (346\,000 steps in total). To
measure the cost of the recipe itself we trained once more from random weights with the final recipe: 60\,000
steps, 3.4 hours on one Nvidia H200 graphics card (Figure~\ref{fig:training}). This single run is not worse than
the released model in intelligibility or speaker identity: its mean word error with native voices is 2.20\,\% \ci{1.76}{2.66}, and the paired difference to
the released model on the same sentences is $-0.18$ points \ci{-0.46}{0.10}; for the three voices that read all
languages the differences are $-0.55$ \ci{-1.03}{-0.06} (the German voice, for which the single run is the better
one), $-0.28$ \ci{-0.71}{0.13} and $-0.11$ \ci{-0.54}{0.32}.
Speaker similarity is within 0.03 of Table~\ref{tab:sim} in every cell (Table~\ref{tab:fs}). The predicted
naturalness is 0.09 lower \ci{0.07}{0.10}, most of all in Serbian and English. The validation losses
are flat after about two hours, so the word error and the speaker similarity reported in this paper are reproduced
by a single 3.4-hour run on one graphics card, and the released checkpoint, with almost six times as many steps, is not better in
either; whether its higher predicted naturalness is the effect of longer training or the variation between runs
we cannot say from one run.

\section{Diagnosis: why low voices sounded robotic}
\label{sec:robotic}

The first versions of the model had low word error and good speaker similarity, and several voices,
most of all low male voices, sounded robotic to the listener who followed the development (one of the authors).
This section reports how the fault was located and repaired inside training, because the route may be useful for
other small models with a source--filter vocoder.

The route had four steps, summarised in Table~\ref{tab:fixes}: three faults in the pitch path
(Section~\ref{sec:pitchpath}), a stage-by-stage test that placed the remaining fault in the output of the acoustic
stack (Section~\ref{sec:ladder}), a repair inside training (Section~\ref{sec:repair}), and a check of what the usual
measures saw of all this.

\begin{table}[t]
\centering
\caption{What was heard, what caused it, and what removed it. Ratios are to recordings of the same reader
(1 = as in recordings).}
\label{tab:fixes}
\small
\setlength{\tabcolsep}{4pt}
\renewcommand{\arraystretch}{1.2}
\begin{tabular}{L{2.8cm}L{3.7cm}L{4.0cm}L{4.3cm}}
\toprule
Heard & Cause & Fix & Measure, before $\rightarrow$ after \\
\midrule
Flutter in low voices & predicted pitch changes direction every few frames & smoothing filter of seven frames on the
predicted pitch & turns per second 20.7--32.9 $\rightarrow$ 9.0--16.0 (recordings 5.5--9.8) \\
Hum in pauses, long silences & pitch tracker marks pause frames as voiced; untrimmed clips & pauses set to unvoiced,
clip edges trimmed, outlying pitch values masked & voiced frames far below the reader's pitch, worst voices: 60--68\,\%
$\rightarrow$ 0--3\,\% \\
Flat intonation & the pitch predictor averages & loss on the spread of the 25-frame average of pitch & pitch movement
0.6--0.8 $\rightarrow$ 0.72--1.07 \\
Buzz in low voices, even with ideal controls & envelope of 80 cepstral coefficients is too coarse & 200 coefficients &
peakedness of the oracle, male voices: 1.02--1.60 $\rightarrow$ 0.87--1.41 \\
Robotic low voices & acoustic stack returns an over-smoothed envelope & envelope-spread loss & spread of the envelope
0.68--0.82 $\rightarrow$ 0.89--0.99 \\
\bottomrule
\end{tabular}
\end{table}

\subsection{Three causes in the pitch path}
\label{sec:pitchpath}

The recordings brought three problems in the pitch path.

\begin{figure}[t]
\centering
\includegraphics[width=0.49\linewidth]{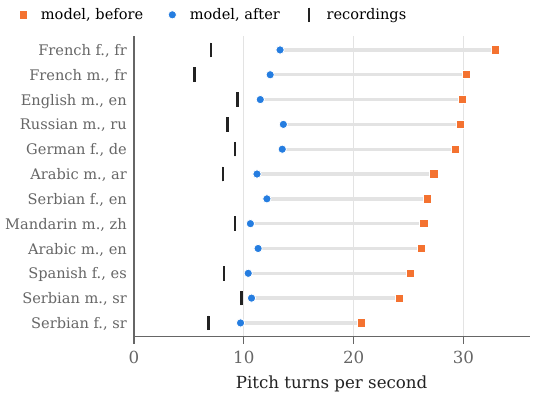}\hfill\includegraphics[width=0.49\linewidth]{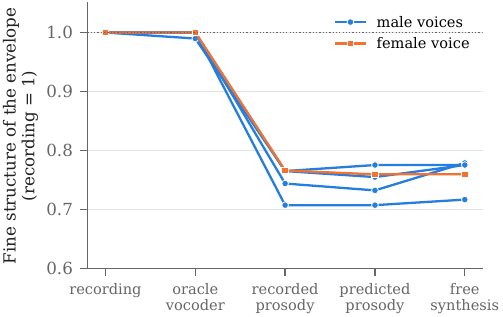}
\caption{Left: how often the pitch curve changes direction, in recordings and in the model before and after the seven-frame smoothing filter (the model after it also has silent pauses and trimmed clip edges). Right: fine structure of the spectral envelope of the same clip at each stage of the model, relative to the recording (the numbers of Table~\ref{tab:ladder}).}
\label{fig:turns}
\end{figure}

The first was a zigzag in the predicted pitch, which changed direction from frame to frame about three times as
often as recorded pitch and was heard as a flutter in low voices. A short smoothing filter on the predicted pitch
(seven frames, inside the model) removed it; losses on the frame-to-frame difference of pitch, which we tried
first, also flatten the melody and are not used. Over twelve voice--language pairs, recorded pitch turns 5.5--9.8
times per second, while the model's pitch turned 20.7--32.9 times before the filter, 9.0--16.0 times with it, and
9.7--13.6 times once the pauses had also been cleaned as described next (Figure~\ref{fig:turns}).

The second was a hum in pauses. The pitch tracker marks some frames in pauses as voiced, and the model learned to
hum there, far below the reader's range. Setting pauses to unvoiced in the training targets, trimming clip edges
and masking pitch values far from the reader's range removed it. For six of nine readers examined, the tracker
marked 27--55\,\% of pause frames as voiced, almost all of them (98--100\,\%) far below the reader's pitch. In the
worst case, two French voices, 60--68\,\% of the model's voiced frames lay below 0.6 of the reader's pitch and the
median pitch was 51\,Hz instead of 211\,Hz; after the fix the share is 0--3\,\% for all voices. The same fix removed
long silences that the model had learned from untrimmed clips (mean sentence length for one voice: 6.0\,s before,
2.2\,s after).

The third was flat or exaggerated intonation. Without any statistic-matching loss, pitch movement was 0.6--0.8 of
that of the recordings. A loss on the frame-level spread of pitch overshot and produced a slow wobble, whereas the
loss on the spread of the 25-frame moving average (Section~\ref{sec:training}) brought the movement to 0.72--1.07 of
that of the recordings for eight voices, without the wobble. Studio voices with very lively intonation stay below
their recordings (0.72--0.87). After these three fixes the complaint remained for low male voices.

\subsection{Locating the fault: one stage at a time}
\label{sec:ladder}

To find where the remaining fault arises, we passed the same recorded clip through the model in four stages. In
the first stage, the \emph{oracle vocoder}, there is no network: the per-frame controls of the vocoder are fitted
to the recording by gradient descent, which is the best the vocoder can do. In the second stage, \emph{recorded
prosody}, the acoustic stack and the vocoder are driven by recorded durations, pitch, voicing and energy. The
third stage, \emph{predicted prosody}, replaces the recorded pitch, voicing and energy by the network's own, and
the fourth stage, \emph{free synthesis}, predicts everything, durations included.

With an envelope of 80 cepstral coefficients, with which we began, the oracle itself buzzed on low voices: 80 coefficients at
24\,kHz span 3.3\,ms and draw spectral detail no finer than about 300\,Hz. With 200 coefficients (8.3\,ms, 120\,Hz)
the oracle sounded like the recording.
Measured as peakedness inside a pitch period relative to the recording (1 = equal; four bands, four male voices),
the oracle gave 1.02--1.60 with 80 coefficients and 0.87--1.41 with 200; for the two female voices the change was
within 0.08. Going further to 400 coefficients, or to a longer filter window, changed the peakedness by at most
0.05, so we stayed at 200.

With 200 coefficients the defect appeared at the second stage, with everything recorded except the acoustic stack
(Table~\ref{tab:ladder}): the fault is the acoustic stack's output, not the vocoder and not the prosody.

\begin{table}[t]
\centering
\caption{The same recorded clip through the model one stage at a time, for five clips of the training set. \emph{Depth}: deviation of
the mel spectrum of voiced frames from its linear trend (dB). \emph{Fine structure}: r.m.s.\ of the cepstrum between
0.25 and 1\,ms ($\times 1000$). The oracle vocoder reproduces both; the loss appears as soon as the acoustic stack
is in the path, and does not grow when prosody is predicted.}
\label{tab:ladder}
\small
\begin{tabular}{lccccc}
\toprule
Clip (voice) & Recording & Oracle vocoder & Recorded prosody & Predicted prosody & Free \\
\midrule
English male, 1 & 7.49 / 106 & 7.51 / 106 & 6.17 / 75 & 6.19 / 75 & 6.30 / 76 \\
English male, 2 & 7.47 / 98 & 7.50 / 97 & 6.74 / 75 & 6.62 / 76 & 6.55 / 76 \\
German male & 7.53 / 86 & 7.56 / 86 & 5.66 / 64 & 5.86 / 63 & 5.90 / 67 \\
Russian male & 6.85 / 98 & 6.88 / 98 & 5.47 / 75 & 5.61 / 74 & 5.65 / 76 \\
English female & 9.75 / 154 & 9.80 / 154 & 8.89 / 118 & 8.74 / 117 & 8.81 / 117 \\
\bottomrule
\end{tabular}
\end{table}

To characterise the fault, we measured the spread over time of the low-quefrency cepstral coefficients of voiced frames---how much the
envelope moves, i.e.\ formant contrast. The model had 68--82\,\% of the spread of the same readers' recordings.
This is the over-smoothing known from statistical parametric synthesis \citep{toda2005gv,toda2007gv} and noted for
signal-processing vocoders driven by predicted features \citep{agrawal2024ddsp,ren2022oversmooth}: a regression trained
with an L1 spectral loss returns the average of the envelopes that fit the input.

Before changing the training we multiplied the predicted cepstral coefficients (all but the first few, which carry
loudness and tilt) by 1.25 and 1.5 at synthesis time. The listener preferred 1.25 to both the unchanged model and
1.5. A post-filter confirmed the diagnosis, but we wanted the fix in the model.

\subsection{Repair in training}
\label{sec:repair}

\begin{figure}[t]
\centering
\includegraphics[width=0.6\linewidth]{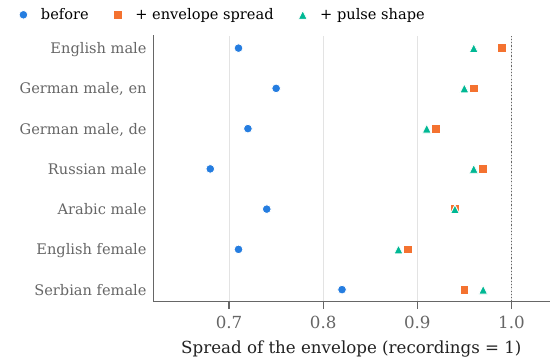}
\caption{Spread of the spectral envelope over time relative to recordings of the same reader, for seven voice--language pairs: before the repair, with the envelope-spread loss, and with the pulse-shape loss added.}
\label{fig:envelope}
\end{figure}

The envelope-spread loss of Section~\ref{sec:training} asks each cepstral coefficient to vary over an utterance as
much as it does in the recording. Continued training with this loss (weight 5) raised the spread from 0.68--0.82 to
0.89--0.99 of the recordings' (Figure~\ref{fig:envelope}). The spread of the five-frame average rose with it and the frame-to-frame change rose
less, so the loss was met by deeper formant movement and not by flicker.
Table~\ref{tab:robotic} gives the measures. Its three columns are three checkpoints and not one chain: the model
before the repair (step 340\,000), that model trained for 20\,000 further steps with the envelope-spread loss, and
the released model, which is the model before the repair trained for 6\,000 further steps with the
envelope-spread and the pulse-shape loss together. The repaired models therefore also differ from the model
before the repair in the number of training steps; that the change belongs to the loss is supported by the
scaling of the cepstral coefficients described above, which involved no training and which the listener
preferred. Word error did not change: on the same 100 sentences per language the
model before the repair differs from the released model by $-0.11$ points \ci{-0.33}{0.10} and the model with the
envelope-spread loss by $-0.10$ \ci{-0.33}{0.12}. Speaker similarity moved little: in a first test of two voices
in all eight languages it rose in all 16 pairs, by 0.02--0.04, and in the own-language test of the table it rose
for two of three voices and fell by 0.01 for the third. Predicted naturalness rose by 0.15 \ci{0.14}{0.17}, most of
all for the Arabic male voice ($+0.56$).

\begin{table}[t]
\centering
\caption{Envelope spread and peakedness inside a pitch period, as a ratio to recordings of the same reader
(1 = as in recordings), and the usual measures for the same models. Word error: native voices, 100 sentences per
language; predicted naturalness: the same clips. Speaker similarity: mean of three voices (German male, English female, Serbian female), each in its own
language, 100 clips each. Listener's judgement: that of the one listener who followed the development.}
\label{tab:robotic}
\small
\begin{tabular}{lccc}
\toprule
 & Before & Envelope spread & Envelope spread and \\
 & & ($+20\,000$ steps) & pulse shape ($+6\,000$ steps) \\
\midrule
Envelope spread & 0.68--0.82 & 0.89--0.99 & 0.88--0.97 \\
Peakedness, four bands & 0.73--1.26 & 0.69--1.23 & 0.88--1.09 \\
Word error, mean of 8 languages (\%) & 2.26 & 2.27 & 2.37 \\
Speaker similarity, own language & 0.67 & 0.69 & 0.69 \\
Predicted naturalness (UTMOS) & 3.25 & 3.41 & 3.48 \\
Listener's judgement & robotic & clearly better & same as previous \\
\bottomrule
\end{tabular}
\end{table}

The pulse-shape loss gave a negative result. A second measure had tracked the complaint during the diagnosis: how peaked the amplitude envelope is inside a
pitch period. The pulse-shape loss narrowed it from 0.69--1.23 to 0.88--1.09 of the recordings' over four bands and seven
voice--language pairs. In a comparison of five versions on seven voices the listener heard no difference between the model with and without
this loss, although the predictor of naturalness rated the model with it 0.07 higher \ci{0.06}{0.09}; the two
models also differ in the number of training steps. A measure
that follows a defect is not necessarily a handle on it.

The listener judged the final model as having ``perhaps a little'' of the robotic quality left in some male
voices. Two candidates are untested: noise that is not timed to the glottal pulses above 4--6\,kHz, and the small
amount of speech for the male voices concerned.

For evaluation, the lesson is that word error was the same before and after the repair and speaker similarity
moved by 0.02, less than the difference between two voices of the same model: a defect that decided whether the
model was acceptable to a listener left word error untouched and moved speaker similarity by an amount nobody
would act on. The learned predictor of naturalness moved more: between the model before the repair and the
released model it rose by 0.23 on its five-point scale \ci{0.21}{0.24}, and by 0.68 for the Arabic male voice. It
is not a substitute for the listener, however. In this paper it also moved by 0.07 for a loss in which the
listener heard nothing, by 0.09 between the released model and a single run with the final recipe (Section~\ref{sec:cost}) and by 0.19
between streaming and whole-sentence models that we did not compare by ear (Section~\ref{sec:stream}). We
therefore recommend reporting it next to the other two measures for small models, as the one of the three that
moved with the defect, without relying on its small differences.

\section{Limitations}
\label{sec:limits}

The evaluation rests on automatic measures and on the ear of one listener. Word error is measured by one
recogniser, whose own error differs by language and which sometimes repeats a phrase; we did not measure its error
on recordings of the same readers, so that the higher error of Arabic and Serbian cannot be divided between the
model and the recogniser. With one hundred sentences per language the intervals are one to two
points wide either way. Every model was trained once: the intervals cover the choice of test sentences and readers
and not the variation between training runs, and where we report that two models do not differ, the statement
holds within those intervals and for that pair of runs. Speaker similarity is measured by networks that react to the language spoken and that are of the
same family as the network with which the FLEURS-R voices were defined. The predictor of naturalness was trained
on English listening tests and is not calibrated for the
other languages; it rates the other small systems and the large cloning systems above ours, and it moved by
comparable amounts with and without a difference that the listener could hear. The test
sentences are short everyday sentences, so that long-form reading, numbers and abbreviations
are not tested.

The data also set limits. Three of the eight languages (Spanish, Mandarin and Russian) rest entirely on FLEURS-R
readers, most of whom have less than an hour of speech after filtering (Table~\ref{tab:voices}); these recordings
are restored from 16\,kHz, and the reader labels are our own clustering, which may merge or split
people. The Serbian single-reader set is free by its author's statement, and we could not verify the origin of
its texts.
Voices with a few minutes of recordings are less similar to their reader than voices with hours: the median
similarity is 0.57 below 15 minutes and 0.67 above one hour, and the five voices below 0.5 all have at most 21
minutes (Figure~\ref{fig:voices}), although their word error is not higher. Cross-lingual reading carries an accent that we did not measure, and it keeps the reader's identity reliably only
for voices with about half an hour of recordings or more: among the 51 voices with less, the reader is the nearest
of the 88 for 58\,\% of the clips in foreign languages, and for ten of them for fewer than 20\,\%
(Section~\ref{sec:shared}).

The remaining limits concern the sound itself and the cloning variant. A small residue of the robotic quality
remains in some male voices, and the cloned speech has less energy above 6\,kHz than
recordings. Zero-shot cloning, with pulling, reaches about 70\,\% of the similarity of the large models in English, and its speech is
attributed to the right reader among 60 for 30--43\,\% of the readers, against 87--100\,\% for theirs. Keeping the
cloned voice the same across languages costs 1.2 points of word error, most of it in Serbian (8.0\,\% against
3.3\,\%) and Arabic, and the speaker networks that pull the voice were given only English recordings of the reader,
so that some of the reader's English pronunciation may be pulled with it (Section~\ref{sec:clone}). The cloning
model also depends on an external speaker-verification model of about 95 million
parameters with a share-alike licence, needed once for every new voice, which the table-voice model does not need.
The parameter counts in this paper are those of the synthesiser. The text front ends bring their own small models
and dictionaries, which account for most of the 1.2--1.4\,GB a process holds, and speed and memory were measured
on a server processor only, not on a phone or in a browser. Fine-tuning a voice was run on a graphics card.
Emotion, style control and non-speech sounds are outside the scope of the model.

\section{Ethical considerations}

Voice cloning can be used to imitate a person without consent. The cloning model was trained only on readers of
public corpora (the voices it meets as speaker embeddings are audiobook readers of LibriTTS-R), we did not clone
identifiable people from web or parliamentary recordings, and the
similarity it reaches (Section~\ref{sec:clone}) is below that of systems already public. We release its weights, like those
of the table-voice model, for research and other non-commercial use; commercial use requires the agreement of \anon{Factory
Group}{the authors' organisation}, and the terms of the release forbid cloning the voice of a person without that person's consent. The model does
not watermark its output.

\section{Conclusion}
\label{sec:conclusion}

This paper has shown that one architecture with fewer than five million parameters, trained on 123
hours of freely licensed recordings, can speak eight languages intelligibly, let a voice recorded in one language
read the other seven (at a cost of 0.4 points of word error on average over all 88 voices), stream with an
output that matches the whole-utterance output to a residual 59\,dB below the signal, and run 16--69 times faster than real time on
one processor core; one training run of 3.4 hours on one graphics card reproduces its word error and speaker
similarity. The synthesiser is about one hundredth the
size of the cloning systems it was compared with and a fraction of the size of the other small systems.
The design rests on three choices: voice and language enter the network as separate tables, attention and
convolutions are confined to chunks of words and the past, and the training losses match the temporal spread of
pitch and of the spectral envelope to that of the recordings. The second was measured against a model without
it: word error and speaker similarity did not differ, and predicted naturalness was 0.19 lower on its five-point
scale.

The size of the model shows in the voice of an unseen speaker. From one sample the model clones with a lower word
error than the two large systems but reaches about two thirds of their speaker similarity in English and, trained
on recordings alone, stays near the level of a different speaker in the other languages. A training stage that
speaks the cloned voice in the languages its speaker never recorded and pulls that speech to the speaker with two
frozen speaker networks makes the voice as similar to the speaker in those languages as in English (0.40) and widens its margin over
other speakers from 0.13 to 0.21, for 1.2 points of word error; with one network as the judge, that network was satisfied while an independent one registered almost no change. One minute of
the speaker's speech and four minutes of fine-tuning close more than half of the remaining distance to the large
systems in English; in the other languages the pulled model, from one sample, stays ahead of the fine-tuned voice. Voices with little data and low male voices remain weaker than the rest. The work
also carries a lesson for evaluation: the reported quality was reached only after an over-smoothed spectral
envelope, which made low voices sound robotic, had been reduced; word error did not register the defect or its
repair and speaker similarity moved by 0.02, whereas a learned predictor of naturalness moved by 0.23. A small
model should therefore not be judged by the first two measures alone, and the third is no substitute for
listening.
The most direct extensions are a judge of content that keeps the pronunciation of each language in place while
the voice is pulled, so that the same voice across languages no longer costs word error in Serbian and Arabic,
readers recorded in more than one language, and more speech for the low male voices. The code, the recipes and the model are released.

\section*{Acknowledgements}
The computing resources for training the models were provided by the Office for Information Technologies and
eGovernment of the Government of the Republic of Serbia, on the National Platform for Artificial Intelligence.

\bibliographystyle{unsrtnat}
\bibliography{refs}

\appendix
\section{Reproducibility}
\label{app:repro}
\appendixreset

\paragraph{Code.} \anon{\url{https://github.com/andrijaster/small_tts}}{A public repository, whose address is given on the title page and withheld here for review}. The package (\texttt{src/tiny\_voca}), the recipes from public corpora
to trained models (\texttt{recipes/}), the evaluation (\texttt{eval/}) and the diagnostics of
Section~\ref{sec:robotic} (\texttt{analysis/}) are released under Apache-2.0.

\paragraph{Use of AI tools in the work.} The code of the experiments was written, and the experiments were run and
analysed, with the assistance of an AI coding assistant (Claude, Anthropic) under the supervision of the authors, who
checked the results reported here. The sentences of the language-identification test
(Section~\ref{app:langid}) were written by a language model.

\paragraph{Training recipe of the released model.}
\begin{itemize}
\item Batches of 9\,000 frames, at most 32 utterances; AdamW with $\beta=(0.8, 0.99)$ and weight decay 0.01 (none for the
  discriminators); learning rate $3\cdot10^{-4}$ with a warm-up of 1\,000 steps and a continuous decay with a half-life of
  300\,000 steps; gradient clipping at norm 10.
\item Adversarial training from step 8\,000, faded in over 3\,000 steps: five period and three spectrogram discriminators, least-squares loss,
  feature matching with weight 30, two windows of 8\,192 samples per utterance. At every step the adversarial term is rescaled so that the norm of its gradient at the waveform is
  0.7 of that of the reconstruction losses; fixed weights left it under 1\,\% and so switched off. The discriminators have 2\,675\,312 parameters.
\item Loss weights: duration 1, pause 1, pitch 2, voicing 1, energy 1, auxiliary mel layer 2, multi-resolution spectral loss 2, mel 10,
  pitch movement 2, envelope spread 5, pulse shape 10. The frame-difference terms on pitch and energy that the code
  also offers are off (weight 0).
\item Data options: silent pauses, edges trimmed by 6 and 10 frames, pitch further than 0.55 (log pitch) from the clip's median
  counted with weight 0.1. Recorded prosody is given to the acoustic stack for the first 3\,000 steps and its share falls to zero
  over the next 7\,000.
\item Model: 192 channels, 4 heads, feed-forward 640, kernel 7; 4/2/5 blocks; 200+16 harmonic and 32 noise
  cepstral coefficients; chunks of 3 words in use and random chunk borders in training; pitch filter of 7 frames.
\item The released checkpoint is at step 346\,000 and was reached in stages (envelope widened from 80 to 200
  coefficients and the statistic-matching losses added during training). A single run of 60\,000 steps from random weights with the final
  recipe gives the same word error and similarity (Table~\ref{tab:fs}) and a predicted naturalness 0.09 lower (Table~\ref{tab:utmos}).
\end{itemize}

\paragraph{Text front ends.} Table~\ref{tab:frontends} lists the converter of every language. The inventory has 151
symbols (134 phones, 12 punctuation marks, 5 special symbols); the 76 symbols of the English model we started from
are a subset. Stress is a feature beside the phoneme, with 13 levels: none, primary and secondary stress (English;
level 1 also marks the stressed vowel of Spanish and Russian), five levels for the Mandarin tones, and five for the
Serbian accented and long syllables. French, German and Arabic carry no stress mark.

\begin{table}[!htbp]
\centering
\caption{Text front ends. ``Rules'' are hand-written rules in our code.}
\label{tab:frontends}
\footnotesize
\setlength{\tabcolsep}{4pt}
\begin{tabular}{lp{0.47\linewidth}p{0.36\linewidth}}
\toprule
Language & Text to phonemes & Stress, tone, accent \\
\midrule
Serbian & rules (letter table; Cyrillic first written in Latin) & pitch accent and length from an accent dictionary; none without it \\
English & dizione 0.1.0 \citep{dizione}: dictionary built from CMUdict, a small model for unknown words, rules (Apache-2.0) & primary and secondary stress \\
French & gruut 2.4.0 \citep{gruut} (MIT), with our corrections and liaison rules & none \\
Mandarin & pypinyin 0.55.0 \citep{pypinyin} with tone sandhi, pinyin mapped to symbols & four tones and the neutral tone, on the final \\
German & Montreal Forced Aligner dictionary \citep{mfa} (CC BY 4.0), compounds split into dictionary words, spelling rules for the rest & none \\
Spanish & rules & from the written accent or the last-letter rule \\
Russian & silero-stress 1.5 \citep{silerostress} (MIT), then rules (soft consonants, vowel reduction, voicing) & stressed vowel \\
Arabic & catt-tashkeel 1.0.2 \citep{catt} (Apache-2.0) adds the short vowels, then rules (long vowels, gemination, article, pausal forms) & none \\
\bottomrule
\end{tabular}
\end{table}

\paragraph{Voices.} Table~\ref{tab:voices} lists the 88 voices with their source, language, sex and minutes of speech.

\paragraph{Baselines.} All systems are run with their default synthesis settings and a fixed random seed.
\emph{Piper} (\texttt{piper-tts} 1.8.0, ONNX Runtime 1.32.0): the medium voices \texttt{en\_US-lessac}, \texttt{fr\_FR-siwis},
\texttt{de\_DE-thorsten}, \texttt{es\_ES-davefx}, \texttt{ru\_RU-irina}, \texttt{zh\_CN-huayan} and \texttt{ar\_JO-kareem}; its voice
listed as \texttt{sr\_RS} is Lower Sorbian and was not used. \emph{Kokoro} (\texttt{kokoro} 0.9.4, checkpoint \texttt{hexgrad/Kokoro-82M}): voices \texttt{af\_heart} and
\texttt{zf\_xiaoxiao}. \emph{MMS-TTS} (\texttt{transformers} 5.24.0): \texttt{facebook/mms-tts-}\{\texttt{eng}, \texttt{fra}, \texttt{deu},
\texttt{spa}, \texttt{rus}, \texttt{ara}\}. These three run on one core of a Xeon Platinum 8480C (one thread, the process
pinned to the core), as our models do, after one warm-up sentence per language.
\emph{XTTS-v2} (\texttt{coqui-tts} 0.28.0) and \emph{OmniVoice} (\texttt{omnivoice} 0.2.1, half precision) run on one
H200 graphics card with the reference clip of the cloning test set; their speed is therefore not measured under the
same conditions as ours. Scoring: \texttt{openai/whisper-large-v3} with the language given;
\texttt{speechbrain/spkrec-resnet-voxceleb} for speaker similarity and \texttt{speechbrain/spkrec-ecapa-voxceleb}
as the second network; the UTMOS22 strong learner in the \texttt{SpeechMOS} release 1.2.0 for predicted naturalness.
The speaker embedding of the cloning model, which is also the first judge of the pulling stage, is
\texttt{microsoft/wavlm-base-plus-sv}; the second judge is \texttt{speechbrain/spkrec-ecapa-voxceleb}, the second scoring network above, which is
therefore not used to score the pulled model.
The sentences of the cloning test are the common sentences taken in rotation.

\section{Additional results}
\label{app:more}
\appendixreset

This appendix holds the tables behind the short statements of Sections~\ref{sec:data} and~\ref{sec:experiments}: validation measures, streaming and throughput, rejected clips,
language identification, cloning by language, the run from scratch, every voice, fine-tuned voices, and
predicted naturalness.

\subsection{What the network predicts, on held-out sentences}

Table~\ref{tab:val} gives the validation measures of the released checkpoint on 96 held-out sentences. The mel
loss is the same when the acoustic stack is given recorded and predicted prosody (durations and the pitch of the
oscillator are the recorded ones in both cases), so that predicted pitch, voicing and energy as inputs cost
nothing; the remaining error arises in the acoustic stack and the vocoder (compare Section~\ref{sec:robotic}).
The spread and peakedness ratios of this table are computed in training conditions, with recorded durations and
pitch, and are therefore nearer to one than the ratios of Table~\ref{tab:robotic}, which are for free synthesis.

\begin{table}[!htbp]
\centering
\caption{Released checkpoint (step 346\,000) on held-out sentences.}
\label{tab:val}
\small
\begin{tabular}{lr}
\toprule
Measure & Value \\
\midrule
Pitch error (voiced frames) & 1.64 semitones \\
Voicing accuracy & 94.6\,\% \\
Pause placement accuracy & 94.4\,\% \\
Total duration, predicted / recorded & 0.949 \\
Duration error per utterance & 9.2\,\% \\
Pitch spread, predicted / recorded & 0.889 \\
Envelope spread, generated / recorded & 1.000 \\
Peakedness, generated / recorded & 0.989 \\
Mel loss with recorded prosody & 0.723 \\
Mel loss with predicted prosody & 0.724 \\
\bottomrule
\end{tabular}
\end{table}

\subsection{Streaming in detail}

\begin{table}[!htbp]
\centering
\caption{Word-by-word streaming on one processor core, 40 common sentences per language, two voices (German male /
English female): speed, computation time to the first audio (median and 95th percentile) and word error of the
streamed audio. The word error differs from Table~\ref{tab:wer} only because it is over 40 of the 100 sentences.}
\label{tab:streamfull}
\footnotesize
\setlength{\tabcolsep}{2.5pt}
\begin{tabular}{lcccccccc}
\toprule
 & sr & en & fr & zh & de & es & ru & ar \\
\midrule
Speed ($\times$ real time) & 55 / 62 & 54 / 64 & 28 / 30 & 54 / 69 & 52 / 62 & 55 / 64 & 68 / 58 & 18 / 16 \\
First audio, median (ms) & 22 / 17 & 20 / 15 & 19 / 13 & 32 / 25 & 21 / 16 & 19 / 14 & 17 / 20 & 80 / 80 \\
First audio, 95th pct.\ (ms) & 29 / 23 & 27 / 23 & 35 / 29 & 50 / 42 & 27 / 22 & 27 / 21 & 25 / 29 & 135 / 146 \\
Word error (\%) & 5.7 / 5.4 & 1.6 / 1.3 & 2.2 / 3.5 & 1.8 / 3.2 & 4.2 / 3.2 & 2.6 / 1.3 & 2.0 / 1.3 & 12.6 / 7.8 \\
\bottomrule
\end{tabular}
\end{table}

\begin{table}[!htbp]
\centering
\caption{Throughput on processor cores (Xeon Platinum 8480C): $N$ processes at once, one core each, every process
fed 10 sentences in each of the eight languages word by word. Speed is the sum over processes of audio seconds per
second of computation.}
\label{tab:capacity}
\small
\begin{tabular}{lrrrrr}
\toprule
Processes & 1 & 2 & 4 & 8 & 16 \\
\midrule
Total speed ($\times$ real time) & 39.3 & 71.1 & 142.7 & 251.1 & 383.5 \\
Per process & 39.3 & 35.5 & 35.7 & 31.4 & 24.0 \\
First audio, median (ms) & 22 & 23 & 25 & 28 & 39 \\
First audio, 95th percentile (ms) & 123 & 119 & 125 & 133 & 145 \\
Largest resident memory of a process (MiB) & 1\,139 & 1\,131 & 1\,139 & 1\,294 & 1\,293 \\
\bottomrule
\end{tabular}
\end{table}

One process that speaks only Serbian: 49.6 times real time, 787\,MiB; only English: 50.2 times, 528\,MiB. The 95th
percentile of the delay in the mixed run is set by Arabic (its diacritisation model). The model file has
18\,512\,136 bytes.

\subsection{Clips rejected by the alignment step}

\begin{table}[!htbp]
\centering
\caption{Clips offered to the pipeline and dropped by it, by language (all splits; of the 71\,507 clips kept, 70\,620 are in the training split, 603 in the validation split and 284 in the test split). Reasons over the training
split, where a clip can be dropped for more than one: a vowel not voiced 1\,329, a phoneme too long 1\,428, weak
alignment 825, low recogniser confidence 195, implausible speaking rate 10.}
\label{tab:reject}
\small
\begin{tabular}{lrrr}
\toprule
Language & Clips & Accepted & Dropped (\%) \\
\midrule
English & 15\,377 & 15\,144 & 1.5 \\
French & 10\,822 & 10\,641 & 1.7 \\
Spanish & 2\,520 & 2\,465 & 2.2 \\
German & 23\,290 & 22\,531 & 3.3 \\
Serbian & 6\,942 & 6\,648 & 4.2 \\
Arabic & 10\,235 & 9\,563 & 6.6 \\
Russian & 2\,349 & 1\,901 & 19.1 \\
Mandarin & 3\,515 & 2\,614 & 25.6 \\
\midrule
All & 75\,050 & 71\,507 & 4.7 \\
\bottomrule
\end{tabular}
\end{table}

\subsection{Language identification}
\label{app:langid}

When no language is given, the language is guessed from the text: character 4-grams and whole words, a separate
model for Cyrillic (Serbian against Russian), a bound on the weight of any single word, and a preference for the
language of the previous sentence. The model (5.3\,MB) is trained on 60\,000 Tatoeba sentences per language. In
streaming the decision is taken from the first three words; when a word pulls clearly towards another language or
the margin is small, up to three more words are awaited (about 3\,\% of ordinary sentences).
The test set has 919 sentences in the eight languages, written for this purpose by a language model in several
categories of everyday text. On it the error is 0.5\,\% from the first three words and 0.2\,\% from whole sentences; on the same sentences
\texttt{langid.py} \citep{langidpy} has 4.4\,\% and \texttt{lingua} \citep{lingua} 14.0\,\%, almost all of it Serbian in Latin script, which it does
not have (1.3\,\% when Croatian and Bosnian are counted as Serbian). On a second, harder set of 680 sentences that begin with a name, a loanword or a word shared between languages,
half of which were set aside while the rules were adjusted, the error from the first words is at most 0.3\,\% on
the half set aside and zero from whole sentences. One sentence takes 0.09\,ms.

\subsection{Cloning by language}
\begin{table}[!htbp]
\centering
\caption{Zero-shot cloning by language (60 unseen readers, English reference): similarity to the reader and to the
other readers, share of readers who are the nearest of the 60 to their own clips in the language (the three clips
taken together), and word error with each sentence's error
capped at one. ``Pulled'' is the model of Table~\ref{tab:clone}; ``pulled harder'' has the gradient of the first
speaker network at 1.0 instead of 0.3 times that of the reconstruction losses.}
\label{tab:clonefull}
\small
\setlength{\tabcolsep}{4pt}
\begin{tabular}{llcccccccc}
\toprule
 & & sr & en & fr & zh & de & es & ru & ar \\
\midrule
Similarity & Ours, plain & 0.248 & 0.384 & 0.210 & 0.236 & 0.262 & 0.250 & 0.243 & 0.231 \\
 & Ours, pulled & 0.426 & 0.402 & 0.366 & 0.402 & 0.412 & 0.399 & 0.417 & 0.412 \\
 & Ours, pulled harder & 0.449 & 0.415 & 0.382 & 0.427 & 0.446 & 0.416 & 0.446 & 0.428 \\
 & XTTS-v2 & -- & 0.569 & 0.429 & 0.467 & 0.494 & 0.473 & 0.459 & 0.480 \\
 & OmniVoice & 0.545 & 0.591 & 0.516 & 0.562 & 0.545 & 0.571 & 0.544 & 0.584 \\
\addlinespace
To other readers & Ours, plain & 0.121 & 0.169 & 0.102 & 0.103 & 0.118 & 0.124 & 0.109 & 0.105 \\
 & Ours, pulled & 0.217 & 0.179 & 0.185 & 0.189 & 0.197 & 0.201 & 0.196 & 0.200 \\
 & Ours, pulled harder & 0.218 & 0.180 & 0.186 & 0.195 & 0.203 & 0.204 & 0.205 & 0.202 \\
\addlinespace
Own nearest (\%) & Ours, plain & 25 & 38 & 22 & 28 & 28 & 32 & 28 & 22 \\
 & Ours, pulled & 35 & 32 & 30 & 37 & 32 & 38 & 42 & 43 \\
 & Ours, pulled harder & 35 & 40 & 30 & 38 & 50 & 40 & 40 & 43 \\
\addlinespace
Word error (\%) & Ours, plain & 3.3 & 1.4 & 2.1 & 1.3 & 3.0 & 1.5 & 1.4 & 6.3 \\
 & Ours, pulled & 8.0 & 1.5 & 2.7 & 1.8 & 3.7 & 1.1 & 2.0 & 8.9 \\
 & Ours, pulled harder & 11.1 & 1.5 & 3.1 & 1.8 & 3.9 & 1.8 & 2.7 & 8.3 \\
 & XTTS-v2 & -- & 1.6 & 3.3 & 2.0 & 4.5 & 1.2 & 4.5 & 9.4 \\
 & OmniVoice & 17.0 & 1.2 & 4.1 & 7.4 & 2.6 & 3.3 & 3.7 & 26.7 \\
\addlinespace
Speed ($\times$) & Ours & 20 & 20 & 16 & 41 & 50 & 53 & 47 & 12 \\
Time per sentence (ms) & Ours & 117 & 104 & 122 & 54 & 43 & 40 & 49 & 183 \\
\bottomrule
\end{tabular}
\end{table}

Energy by band relative to the band below 2\,kHz (dB below it; real recordings: 19.2, 25.8, 28.2, 30.3 for 2--4,
4--6, 6--8 and 8--12\,kHz): our cloned speech in English 22.0, 33.9, 38.5, 39.8; in Serbian 20.0, 31.2, 36.3, 38.3.
The cloned speech is duller than recordings from 4\,kHz upwards.

\subsection{One run from scratch}
Table~\ref{tab:fs} gives the single run of 60\,000 steps with the final recipe (3.4 hours on one H200; 5.4 steps
per second when the machine is not shared). At the end of the run the validation mel loss is 0.737 with predicted
and 0.724 with recorded prosody, the pitch error 1.69 semitones and voicing accuracy 94.4\,\% (released checkpoint:
0.724, 0.723, 1.64, 94.6\,\%).

\begin{table}[!htbp]
\centering
\caption{One run from random weights (60\,000 steps): word error rate (\%) as in Table~\ref{tab:wer}, the paired
difference of the mean to the released model, and similarity to the reader as in Table~\ref{tab:sim}.}
\label{tab:fs}
\footnotesize
\setlength{\tabcolsep}{3.2pt}
\begin{tabular}{lccccccccc@{\hspace{6pt}}c}
\toprule
Voice & sr & en & fr & zh & de & es & ru & ar & mean & $-$ released \\
\midrule
\multicolumn{11}{l}{\emph{Word error rate (\%)}} \\
Native & 2.6 & 1.7 & 1.9 & 1.0 & 2.7 & 0.9 & 1.0 & 5.7 & 2.20 \ci{1.76}{2.66} & $-0.18$ \ci{-0.46}{0.10} \\
German male & 4.5 & 1.3 & 2.7 & 2.0 & 2.7$^\ast$ & 1.3 & 1.2 & 8.5 & 3.02 \ci{2.50}{3.58} & $-0.55$ \ci{-1.03}{-0.06} \\
English female & 4.1 & 1.7$^\ast$ & 2.4 & 1.8 & 2.9 & 1.4 & 1.7 & 6.5 & 2.83 \ci{2.31}{3.35} & $-0.28$ \ci{-0.71}{0.13} \\
Serbian female & 2.6$^\ast$ & 1.5 & 4.2 & 2.2 & 2.7 & 1.1 & 1.7 & 7.0 & 2.89 \ci{2.36}{3.46} & $-0.11$ \ci{-0.54}{0.32} \\
\midrule
\multicolumn{11}{l}{\emph{Similarity to the reader}} \\
German male & 0.627 & 0.620 & 0.579 & 0.605 & 0.687$^\ast$ & 0.548 & 0.612 & 0.624 & & \\
English female & 0.518 & 0.633$^\ast$ & 0.457 & 0.489 & 0.541 & 0.520 & 0.508 & 0.521 & & \\
Serbian female & 0.732$^\ast$ & 0.589 & 0.580 & 0.618 & 0.656 & 0.670 & 0.720 & 0.672 & & \\
\bottomrule
\end{tabular}
\end{table}

\subsection{Each voice against its amount of speech}
Table~\ref{tab:voices} lists the 88 voices of the released model. Every voice reads 30 of the common sentences in
its own language; ``Error'' is the mean per-sentence word error capped at 1 (character error for Mandarin), ``Sim.''
the mean cosine similarity of the clips to real recordings of the reader, and ``Own'' the share of clips for which
that reader is the nearest of the 88. With 30 sentences a single voice's error is uncertain by several points; the
table is meant for the trend of Figure~\ref{fig:voices}, not for ranking voices.

\begin{table}[p]
\centering
\caption{The 88 voices: language, source, sex, minutes of speech after filtering, word error (\%), similarity to the
reader, and share of clips nearest to the own reader (\%).}
\label{tab:voices}
\scriptsize
\setlength{\tabcolsep}{3pt}
\renewcommand{\arraystretch}{0.92}
\begin{tabular}{llcrrrr}
\toprule
Lang. & Source & Sex & Min. & Error & Sim. & Own \\
\midrule
sr & Serbian reader & F & 461 & 3.0 & 0.73 & 100 \\
sr & FLEURS-R & F & 80 & 3.7 & 0.70 & 100 \\
sr & FLEURS-R & F & 73 & 6.2 & 0.64 & 100 \\
sr & FLEURS-R & F & 70 & 3.2 & 0.63 & 97 \\
sr & FLEURS-R & F & 66 & 4.6 & 0.68 & 97 \\
sr & FLEURS-R & F & 63 & 4.8 & 0.70 & 100 \\
sr & FLEURS-R & F & 56 & 7.1 & 0.68 & 100 \\
sr & FLEURS-R & M & 55 & 6.6 & 0.59 & 100 \\
sr & FLEURS-R & M & 15 & 5.0 & 0.52 & 100 \\
sr & FLEURS-R & M & 15 & 5.5 & 0.61 & 100 \\
sr & FLEURS-R & M & 14 & 7.9 & 0.48 & 93 \\
en & LJSpeech & F & 1426 & 0.0 & 0.65 & 100 \\
en & FLEURS-R & F & 25 & 0.0 & 0.74 & 100 \\
en & FLEURS-R & F & 23 & 0.0 & 0.56 & 87 \\
en & FLEURS-R & M & 23 & 1.0 & 0.56 & 100 \\
en & FLEURS-R & F & 23 & 0.0 & 0.72 & 100 \\
en & FLEURS-R & M & 22 & 0.0 & 0.63 & 100 \\
en & FLEURS-R & F & 22 & 0.3 & 0.59 & 100 \\
en & FLEURS-R & M & 21 & 0.0 & 0.47 & 97 \\
en & FLEURS-R & F & 20 & 0.6 & 0.59 & 100 \\
en & FLEURS-R & F & 20 & 0.0 & 0.61 & 100 \\
en & FLEURS-R & F & 20 & 0.0 & 0.57 & 100 \\
en & FLEURS-R & M & 18 & 1.6 & 0.59 & 100 \\
en & FLEURS-R & F & 18 & 0.0 & 0.50 & 97 \\
en & FLEURS-R & M & 17 & 0.9 & 0.62 & 100 \\
en & FLEURS-R & F & 16 & 0.0 & 0.53 & 83 \\
en & FLEURS-R & F & 15 & 0.0 & 0.65 & 100 \\
en & FLEURS-R & M & 15 & 0.0 & 0.49 & 100 \\
en & FLEURS-R & M & 13 & 0.0 & 0.63 & 100 \\
en & FLEURS-R & M & 10 & 0.0 & 0.53 & 100 \\
fr & SIWIS & F & 540 & 3.1 & 0.67 & 100 \\
fr & FLEURS-R & F & 90 & 2.7 & 0.68 & 100 \\
fr & FLEURS-R & F & 85 & 4.7 & 0.70 & 100 \\
fr & FLEURS-R & M & 78 & 4.8 & 0.56 & 97 \\
fr & FLEURS-R & F & 77 & 2.5 & 0.65 & 100 \\
fr & FLEURS-R & M & 68 & 2.5 & 0.63 & 97 \\
fr & FLEURS-R & F & 50 & 4.2 & 0.60 & 93 \\
fr & FLEURS-R & M & 19 & 5.5 & 0.55 & 100 \\
fr & FLEURS-R & M & 13 & 3.6 & 0.55 & 100 \\
fr & FLEURS-R & F & 7.9 & 3.1 & 0.61 & 100 \\
zh & FLEURS-R & F & 160 & 1.0 & 0.57 & 100 \\
zh & FLEURS-R & F & 66 & 1.5 & 0.69 & 100 \\
zh & FLEURS-R & M & 66 & 4.7 & 0.65 & 100 \\
zh & FLEURS-R & M & 57 & 1.8 & 0.71 & 100 \\
\bottomrule
\end{tabular}\hfill
\begin{tabular}{llcrrrr}
\toprule
Lang. & Source & Sex & Min. & Error & Sim. & Own \\
\midrule
zh & FLEURS-R & M & 40 & 1.7 & 0.55 & 100 \\
zh & FLEURS-R & M & 19 & 1.8 & 0.62 & 100 \\
zh & FLEURS-R & M & 8.6 & 1.4 & 0.45 & 73 \\
de & Thorsten & M & 1174 & 5.7 & 0.68 & 100 \\
de & FLEURS-R & F & 211 & 4.3 & 0.74 & 100 \\
de & FLEURS-R & F & 84 & 3.8 & 0.67 & 100 \\
de & FLEURS-R & M & 74 & 5.5 & 0.64 & 100 \\
de & FLEURS-R & F & 72 & 6.5 & 0.66 & 100 \\
de & FLEURS-R & F & 49 & 4.6 & 0.71 & 100 \\
de & FLEURS-R & M & 21 & 2.9 & 0.65 & 100 \\
de & FLEURS-R & M & 17 & 4.3 & 0.63 & 100 \\
de & FLEURS-R & M & 16 & 2.9 & 0.59 & 100 \\
es & FLEURS-R & F & 96 & 2.5 & 0.71 & 100 \\
es & FLEURS-R & F & 71 & 3.1 & 0.68 & 100 \\
es & FLEURS-R & F & 62 & 2.8 & 0.68 & 100 \\
es & FLEURS-R & M & 59 & 3.3 & 0.67 & 100 \\
es & FLEURS-R & F & 41 & 2.9 & 0.59 & 100 \\
es & FLEURS-R & M & 34 & 2.8 & 0.63 & 100 \\
es & FLEURS-R & M & 26 & 2.8 & 0.62 & 100 \\
es & FLEURS-R & M & 22 & 2.8 & 0.58 & 100 \\
es & FLEURS-R & F & 15 & 2.9 & 0.61 & 100 \\
es & FLEURS-R & F & 8.1 & 2.8 & 0.55 & 93 \\
ru & FLEURS-R & F & 53 & 0.0 & 0.67 & 100 \\
ru & FLEURS-R & M & 47 & 0.9 & 0.60 & 100 \\
ru & FLEURS-R & F & 41 & 0.4 & 0.64 & 97 \\
ru & FLEURS-R & F & 27 & 0.0 & 0.62 & 97 \\
ru & FLEURS-R & F & 25 & 0.0 & 0.54 & 90 \\
ru & FLEURS-R & F & 24 & 0.4 & 0.67 & 100 \\
ru & FLEURS-R & M & 23 & 0.9 & 0.59 & 100 \\
ru & FLEURS-R & F & 21 & 0.7 & 0.74 & 100 \\
ru & FLEURS-R & M & 15 & 1.1 & 0.53 & 100 \\
ru & FLEURS-R & M & 13 & 0.7 & 0.64 & 100 \\
ru & FLEURS-R & M & 13 & 0.4 & 0.58 & 100 \\
ru & FLEURS-R & M & 13 & 1.1 & 0.62 & 100 \\
ru & FLEURS-R & F & 11 & 3.1 & 0.62 & 87 \\
ru & FLEURS-R & M & 6.9 & 0.9 & 0.42 & 87 \\
ar & ClArTTS & M & 633 & 6.0 & 0.61 & 100 \\
ar & FLEURS-R & F & 29 & 9.4 & 0.61 & 100 \\
ar & FLEURS-R & F & 28 & 9.7 & 0.57 & 97 \\
ar & FLEURS-R & F & 15 & 11.8 & 0.63 & 100 \\
ar & FLEURS-R & F & 9.4 & 7.5 & 0.56 & 87 \\
ar & FLEURS-R & F & 9.0 & 10.3 & 0.69 & 100 \\
ar & FLEURS-R & F & 7.0 & 8.5 & 0.50 & 100 \\
ar & FLEURS-R & F & 0.7 & 8.7 & 0.60 & 100 \\
\bottomrule
\end{tabular}

\end{table}

\subsection{Every voice in every language}
Table~\ref{tab:voicesall} sums up the 704 pairs of voice and language of Figure~\ref{fig:voicesall} by language.
Its left part looks at a language as it is read: by its own voices and by the voices recorded in the other seven
languages. Its right part looks at the voices of a language as they read the other seven. The voices recorded in
English and in Arabic keep their identity least in foreign languages; most of them are FLEURS-R readers with less
than half an hour of speech.

\begin{table}[t]
\centering
\caption{Every voice in every language, by language (30 sentences per pair). ``Own'' and ``foreign'' under word
error and similarity: voices recorded in that language and voices recorded in another one, with the 95\,\%
interval of their difference (voices resampled). ``Own (\%)'': share of clips for which the reader of the voice is
the nearest of the 88. Similarity is the cosine to real recordings of the reader.}
\label{tab:voicesall}
\footnotesize
\setlength{\tabcolsep}{3.5pt}
\begin{tabular}{lrccccccccc}
\toprule
 & & \multicolumn{6}{c}{The language is read} & \multicolumn{3}{c}{Its voices read the other seven} \\
\cmidrule(lr){3-8}\cmidrule(lr){9-11}
Language & Voices & \multicolumn{3}{c}{Word error (\%)} & \multicolumn{2}{c}{Similarity} & Own & Error & Sim. & Own \\
 & & own & foreign & difference & own & foreign & (\%) & (\%) & & (\%) \\
\midrule
Serbian & 11 & 1.47 & 1.80 & $+0.34$ {\scriptsize[-0.21, 0.86]} & 0.63 & 0.49 & 70 & 2.68 & 0.55 & 92 \\
English & 19 & 1.27 & 1.06 & $-0.21$ {\scriptsize[-0.62, 0.11]} & 0.59 & 0.45 & 75 & 2.76 & 0.43 & 54 \\
French & 10 & 1.94 & 2.32 & $+0.38$ {\scriptsize[0.16, 0.55]} & 0.63 & 0.44 & 60 & 2.70 & 0.51 & 82 \\
Mandarin & 7 & 1.27 & 1.84 & $+0.57$ {\scriptsize[0.15, 0.99]} & 0.61 & 0.48 & 66 & 2.56 & 0.48 & 71 \\
German & 9 & 2.37 & 2.43 & $+0.05$ {\scriptsize[-0.30, 0.38]} & 0.65 & 0.48 & 75 & 2.93 & 0.51 & 91 \\
Spanish & 10 & 0.57 & 0.54 & $-0.03$ {\scriptsize[-0.23, 0.13]} & 0.64 & 0.47 & 65 & 2.66 & 0.48 & 73 \\
Russian & 14 & 2.48 & 2.55 & $+0.07$ {\scriptsize[-0.51, 0.58]} & 0.60 & 0.51 & 75 & 2.49 & 0.47 & 67 \\
Arabic & 8 & 6.05 & 7.88 & $+1.83$ {\scriptsize[0.56, 3.08]} & 0.59 & 0.51 & 81 & 1.64 & 0.46 & 47 \\
\bottomrule
\end{tabular}

\end{table}

\subsection{Fine-tuned voices}
Table~\ref{tab:ft} gives the similarity of the fine-tuned voices of Section~\ref{sec:finetune} by language for two
speaker networks, and Table~\ref{tab:ftgaps} the paired differences. Each cell of a fine-tuned voice is the mean of
48 clips (12 readers, 4 sentences); the zero-shot rows are the nine readers that are also in the cloning test set
(3 sentences per language). The reference of a reader is the mean embedding of twelve held-out recordings. The
reference clip of the zero-shot systems is one of these twelve for at most one reader; for the others it is a
further recording of the reader. Intervals resample readers 5\,000 times. Table~\ref{tab:ftwer} gives the word error
of the voices fine-tuned on all recordings; with the capped measure, which is a mean over sentences and not a
pooled rate (Section~\ref{sec:measures}), the mean over the eight languages is 4.4\,\%. The numbers quoted in Section~\ref{sec:finetune} for the comparison with zero-shot cloning are
for the nine readers shared with the cloning test; Table~\ref{tab:ft} gives all twelve.

\begin{table}[!htbp]
\centering
\caption{Word error rate (\%; Mandarin: characters) of the voices fine-tuned on all recordings of a reader, mean of
the twelve readers on 100 sentences per language, and of an English table voice of the released model on the same
sentences.}
\label{tab:ftwer}
\small
\setlength{\tabcolsep}{4.5pt}
\begin{tabular}{lccccccccc}
\toprule
Voice & en & sr & fr & zh & de & es & ru & ar & Mean \\
\midrule
English table voice & 1.4 & 4.4 & 3.6 & 2.7 & 2.6 & 0.7 & 2.2 & 7.3 & 3.1 \\
Fine-tuned voices & 2.0 & 6.8 & 3.0 & 2.7 & 3.5 & 1.3 & 2.4 & 11.7 & 4.2 \\
\bottomrule
\end{tabular}
\end{table}

\begin{table}[!htbp]
\centering
\caption{Fine-tuned voices: similarity to the reader by language of the text, and the share of clips (English /
other languages) whose nearest of the twelve readers is the own one.}
\label{tab:ft}
\scriptsize
\setlength{\tabcolsep}{3.5pt}
\begin{tabular}{llccccccccc}
\toprule
Voice & Speech & en & sr & fr & zh & de & es & ru & ar & Own (\%) \\
\midrule
\multicolumn{11}{l}{\emph{ResNet} (one real recording against the reader's others: 0.81; another reader: 0.25)} \\
Fine-tuned & 10 s & 0.48 & 0.32 & 0.30 & 0.31 & 0.37 & 0.32 & 0.31 & 0.33 & 85 / 69 \\
Fine-tuned & 30 s & 0.56 & 0.39 & 0.34 & 0.35 & 0.41 & 0.37 & 0.36 & 0.38 & 94 / 87 \\
Fine-tuned & 1 min & 0.59 & 0.41 & 0.36 & 0.37 & 0.44 & 0.39 & 0.40 & 0.40 & 94 / 92 \\
Fine-tuned & 12--22 min & 0.62 & 0.45 & 0.39 & 0.41 & 0.47 & 0.41 & 0.44 & 0.44 & 100 / 96 \\
\addlinespace[2pt]
Ours, zero-shot (9 readers) & one clip & 0.47 & 0.29 & 0.27 & 0.29 & 0.34 & 0.28 & 0.32 & 0.30 & 78 / 70 \\
XTTS-v2 (9 readers) & one clip & 0.66 & -- & 0.49 & 0.51 & 0.55 & 0.52 & 0.52 & 0.55 & 100 / 98 \\
OmniVoice (9 readers) & one clip & 0.66 & 0.59 & 0.61 & 0.64 & 0.62 & 0.61 & 0.61 & 0.64 & 100 / 100 \\
\midrule
\multicolumn{11}{l}{\emph{ECAPA-TDNN} (one real recording against the reader's others: 0.81; another reader: 0.27)} \\
Fine-tuned & 10 s & 0.52 & 0.31 & 0.26 & 0.31 & 0.35 & 0.34 & 0.31 & 0.30 & 79 / 70 \\
Fine-tuned & 30 s & 0.59 & 0.36 & 0.30 & 0.35 & 0.37 & 0.37 & 0.33 & 0.35 & 90 / 81 \\
Fine-tuned & 1 min & 0.65 & 0.38 & 0.32 & 0.35 & 0.41 & 0.39 & 0.37 & 0.37 & 98 / 87 \\
Fine-tuned & 12--22 min & 0.67 & 0.41 & 0.34 & 0.38 & 0.43 & 0.39 & 0.39 & 0.40 & 100 / 92 \\
\addlinespace[2pt]
Ours, zero-shot (9 readers) & one clip & 0.47 & 0.26 & 0.23 & 0.27 & 0.31 & 0.26 & 0.27 & 0.23 & 74 / 64 \\
XTTS-v2 (9 readers) & one clip & 0.57 & -- & 0.39 & 0.42 & 0.45 & 0.42 & 0.38 & 0.40 & 89 / 89 \\
OmniVoice (9 readers) & one clip & 0.61 & 0.53 & 0.54 & 0.60 & 0.55 & 0.59 & 0.56 & 0.64 & 100 / 99 \\
\bottomrule
\end{tabular}

\end{table}

\begin{table}[!htbp]
\centering
\caption{Fine-tuned voices: paired differences in similarity to the two large zero-shot systems (nine readers), with
95\,\% intervals. ``Other'' is the mean of the
other languages the two systems of a column share.}
\label{tab:ftgaps}
\small
\setlength{\tabcolsep}{5pt}
\begin{tabular}{lcccc}
\toprule
 & \multicolumn{2}{c}{Fine-tuned $-$ XTTS-v2} & \multicolumn{2}{c}{Fine-tuned $-$ OmniVoice} \\
Speech & English & other & English & other \\
\midrule
\multicolumn{5}{l}{\emph{ResNet}} \\
10 s & $-0.18$ & $-0.21$ & $-0.18$ & $-0.31$ \\
 & \ci{-0.27}{-0.09} & \ci{-0.29}{-0.14} & \ci{-0.26}{-0.10} & \ci{-0.37}{-0.24} \\
30 s & $-0.10$ & $-0.15$ & $-0.09$ & $-0.24$ \\
 & \ci{-0.16}{-0.03} & \ci{-0.20}{-0.10} & \ci{-0.14}{-0.04} & \ci{-0.30}{-0.19} \\
1 min & $-0.07$ & $-0.12$ & $-0.07$ & $-0.21$ \\
 & \ci{-0.13}{-0.01} & \ci{-0.18}{-0.07} & \ci{-0.11}{-0.02} & \ci{-0.27}{-0.16} \\
12--22 min & $-0.03$ & $-0.09$ & $-0.03$ & $-0.18$ \\
 & \ci{-0.10}{0.02} & \ci{-0.14}{-0.04} & \ci{-0.08}{0.01} & \ci{-0.23}{-0.13} \\
\midrule
\multicolumn{5}{l}{\emph{ECAPA-TDNN}} \\
10 s & $-0.06$ & $-0.11$ & $-0.10$ & $-0.27$ \\
 & \ci{-0.15}{0.03} & \ci{-0.16}{-0.05} & \ci{-0.17}{-0.03} & \ci{-0.33}{-0.21} \\
30 s & $+0.03$ & $-0.05$ & $-0.01$ & $-0.21$ \\
 & \ci{-0.03}{0.09} & \ci{-0.10}{-0.01} & \ci{-0.07}{0.05} & \ci{-0.27}{-0.15} \\
1 min & $+0.08$ & $-0.03$ & $+0.04$ & $-0.19$ \\
 & \ci{0.04}{0.13} & \ci{-0.08}{0.02} & \ci{-0.02}{0.10} & \ci{-0.25}{-0.13} \\
12--22 min & $+0.10$ & $-0.01$ & $+0.06$ & $-0.17$ \\
 & \ci{0.04}{0.15} & \ci{-0.06}{0.03} & \ci{0.00}{0.12} & \ci{-0.23}{-0.12} \\
\bottomrule
\end{tabular}

\end{table}

\subsection{Predicted naturalness}
Table~\ref{tab:utmos} gives the score of UTMOS by language. The last column is the paired difference to the
reference system of the block on the sentences both have; its intervals are at most $\pm 0.04$ wide.

\begin{table}[!htbp]
\centering
\caption{Predicted naturalness (UTMOS, scale 1--5) by language. Upper block: native voices on the 100 common
sentences per language, and 100 recordings of each of these voices; difference to the released model. Lower block:
zero-shot cloning, 180 utterances per language; difference to our plain cloning model.}
\label{tab:utmos}
\small
\setlength{\tabcolsep}{4pt}
\begin{tabular}{lccccccccc}
\toprule
System & en & sr & fr & zh & de & es & ru & ar & Difference \\
\midrule
Recordings of the voices & 4.40 & 3.53 & 3.52 & 3.22 & 3.28 & 3.61 & 3.17 & 3.20 & -- \\
Released model & 4.27 & 3.65 & 3.23 & 3.36 & 3.36 & 3.48 & 3.22 & 3.28 & -- \\
Before the envelope repair & 4.14 & 3.43 & 3.09 & 3.16 & 3.27 & 3.40 & 2.95 & 2.59 & $-0.23$ \\
With the envelope-spread loss & 4.19 & 3.55 & 3.13 & 3.32 & 3.34 & 3.46 & 3.10 & 3.16 & $-0.07$ \\
From scratch, streaming & 4.02 & 3.25 & 3.26 & 3.40 & 3.37 & 3.42 & 3.11 & 3.30 & $-0.09$ \\
From scratch, whole sentence & 4.29 & 3.77 & 3.36 & 3.39 & 3.42 & 3.69 & 3.20 & 3.48 & $+0.10$ \\
Piper & 4.34 & -- & 3.49 & 3.87 & 3.38 & 2.87 & 3.81 & 3.37 & $+0.13$ \\
MMS-TTS & 4.08 & -- & 3.63 & -- & 3.41 & 3.58 & 3.45 & 3.54 & $+0.15$ \\
Kokoro & 4.48 & -- & -- & 3.78 & -- & -- & -- & -- & $+0.32$ \\
\midrule
Ours, cloning, plain & 4.10 & 3.69 & 3.35 & 3.73 & 3.56 & 3.34 & 3.44 & 3.34 & -- \\
Ours, cloning, pulled & 4.04 & 3.63 & 3.20 & 3.84 & 3.54 & 3.21 & 3.37 & 3.23 & $-0.06$ \\
Ours, cloning, pulled harder & 4.06 & 3.70 & 3.24 & 3.98 & 3.60 & 3.24 & 3.41 & 3.30 & $-0.00$ \\
XTTS-v2 & 4.12 & -- & 3.56 & 3.74 & 3.62 & 3.65 & 3.60 & 3.49 & $+0.13$ \\
OmniVoice & 4.34 & 4.13 & 4.06 & 4.18 & 4.11 & 4.18 & 4.05 & 4.15 & $+0.58$ \\
\bottomrule
\end{tabular}
\end{table}

\end{document}